\documentclass[11pt]{article}
\usepackage{amsmath,amsfonts,amssymb}
\usepackage{graphicx}
\newcommand{\ii}{\iota}
\newcommand{\dd}{\mathrm{d}}
\newcommand{\LL}{\mathcal L}
\begin{document}
\title{Deformation of Solids with Configurational Evolution of Multilevel Internal Structures}
\author{Lev Steinberg\\Independent Researcher, Lexington, Kentucky, USA}
\date{December 5, 2026}
\maketitle
\begin{abstract}
Can solids with unchanged individual measures of internal structural content exhibit different mechanical responses solely because of changes in their relative internal organization? A multilevel Cosserat continuum is developed to investigate this mechanism. Compatible macroscopic kinematics coexist with independent mesoscopic coframe and connection fields and microscopic two-forms. Configurational forces are derived by restricting internal variational power to admissible material transformations and are distinguished from canonical material Noether currents. Dissipative evolution laws permit structural changes and relative redistribution within a common framework. An exact periodic constitutive example establishes that relative organization can change stiffness at fixed individual structural content measures. A phase-alignment model exhibits positive frozen stiffness but negative relaxed tangent, leading to instability under prescribed dead loading within a restricted equilibrium model. Successive loading--unloading calculations demonstrate configurational memory and distinguish structural evolution from redistribution. Comparisons with elementary plasticity and damage models clarify the geometric interpretation without excluding analogous descriptions by advanced constitutive theories. In a two-dimensional periodic shear example, enabling restricted relative translation reduces the sampled maximum local shear by 29.38 percent and the mean reaction by 6.74 percent relative to frozen geometry; spatial, phase and temporal refinement support these numerical findings. Dynamic and thermal balances complement the isothermal examples. The formulation provides a geometrically motivated alternative and extension of existing inelastic theories by explicitly linking mechanical response to multilevel internal geometry. Unrestricted configurational transport, continuum stability and experimental calibration remain open.
\end{abstract}
\section{Introduction}\label{sec:old1}
A central mechanical question is whether the amount of internal structure retained by a solid after loading is sufficient to determine its subsequent deformation. Consider two configurations with the same imposed macroscopic deformation and the same selected measures of mesoscopic and microscopic structural content, but with different relative spatial arrangements. Can their reactions, stiffnesses and local mechanical fields differ, and can mechanical loading itself drive the rearrangement responsible for those differences? The present work examines this question through a multilevel geometric continuum, in which a mixed geometric characteristic provides a constitutive link between the two internal levels. The aim is to identify a mechanism of mechanical evolution, not merely to introduce additional variables capable of fitting a loading curve.

External mechanical loading acts primarily through macroscopic forces and moments in the class of experiments considered here. Constitutive coupling generates internal driving forces even in the absence of directly applied generalized internal loads. Internal excitation and relative redistribution may then change the mechanical reaction and dissipation; their sequence and degree of involvement are outcomes of the coupled equations, rather than prescribed stages. Unloading need not restore the original internal geometry. Retention of selected structural content is not equivalent to preservation of its spatial configuration, and a change of relative organization need not require the formation of new defects or a change in topology.

\subsection{Scientific background}
The Cosserat theory introduced independent rotational kinematics in addition to the motion of material points \cite{cosserat}. Micropolar and micromorphic continuum theories subsequently developed constitutive and dynamical descriptions of internal degrees of freedom \cite{eringen}. These theories motivate the use of additional fields when the internal length scales or orientational organization of a material are relevant to its response. In the present formulation the compatible macroscopic Cosserat kinematics are retained; the additional internal fields are not substitutes for the ordinary mechanical motion.

A different but complementary line of development concerns the geometric description of distributed defects. The non-Riemannian interpretation of continuous dislocation distributions \cite{bilby} provides a foundation for associating incompatibility with material geometry. In a coframe--connection formulation, torsion and curvature describe distinct aspects of internal incompatibility. These geometric measures must be distinguished from the compatible macroscopic deformation, and their evolution requires constitutive information in addition to geometric identities.

The gauge-theoretic formulations of Kadi\'c and Edelen \cite{kadic1983} and Edelen and Lagoudas \cite{edelen1988} provide a foundation for treating translational and rotational defects within geometric continuum field theories. The Riemann--Cartan theory of nonlinear dislocations of Yavari and Goriely \cite{yavari2012} and the exterior-calculus formulation of Cosserat solids by N\'emeth and Adhikari \cite{nemeth2024} illustrate complementary modern developments. The present work shares the geometric language of these approaches, but distinguishes compatible mechanical kinematics from two independent internal structural levels and examines their relative redistribution.

Configurational mechanics originated in the analysis of forces acting on elastic singularities \cite{eshelby}. Noether's variational identities \cite{noether} provide a mathematical framework for relating symmetries to currents and balance identities. The material-force formulations of Maugin and Gurtin \cite{maugin,gurtin} develop the role of material transformations in continuum mechanics. In generalized continua, configurational force and moment expressions have already been derived, including energy--momentum tensors in incompatible microcontinuum theories \cite{lazar}. Thus neither configurational forces nor their application to micropolar media is in itself a new contribution of the present work.

Evolutionary theories of distributed dislocations also provide an important point of comparison. For example, the formulation of Acharya \cite{acharya} couples defect motion and generation to mechanical response. The geometric field theory of dislocation dynamics of Sozio and Yavari \cite{sozio2023} further connects moving frames with finite crystal plasticity. The present work addresses a different constitutive setting: the coupled evolution of independent geometric fields at two internal structural levels. It does not propose a replacement for dislocation-specific transport or generation laws. The dissipative specialization used below draws on the distinction between viscous and rate-independent resistance in the broader theory of history-dependent evolution \cite{mielke,klarbring}; the particular resistance law is a constitutive assumption of this work.

\subsection{Previous geometric and multilevel formulations}
An earlier mesoelastic investigation \cite{steinberg2006} examined strain singularities and mesoscopic momentum. In the more recent formulation \cite{p2}, mesoscopic incompatibility is described within a Cosserat continuum, with configurational forces and moments associated with material invariance and defect transport related to Bianchi identities. The multilevel formulation \cite{p3} introduces independent mesoscopic coframe and connection fields and independent microscopic two-forms with covariant derived characteristics. The latter manuscript is under consideration and is used here as a theoretical reference, not as an independently validated experimental model. The present article retains the compatible mechanical kinematics and introduces a common variational framework for the reciprocal influence of mechanical deformation and internal configurational evolution. Its geometric definitions and representative constitutive example are stated explicitly so that the analysis does not require prior access to that manuscript.

\subsection{Configurational evolution of internal substructures}
A central question is how to describe internal excitation and configurational redistribution within a common variational framework. Independent internal geometric variations define energetic driving covectors, whereas internal material transformations select particular admissible variations of the same fields. The corresponding configurational forces are obtained by projecting the internal driving covectors onto these transformations. This construction permits a distinction between the two types of driving force without presupposing that excitation and redistribution constitute physically independent processes. In particular, configurational power is a restriction of internal variational power; adding it again as independent work would double count that contribution. A constitutive evolution law is needed to determine how these driving forces influence the actual rates of the internal fields.

The proposed formulation retains a common action with kinetic and stored energies, and does not impose an additive separation of the mechanical and internal energetic contributions. Relative material motion is introduced as an admissibility specialization; nonnegative mobility and convex rate-dependent resistance potentials supply possible dissipative closures. The distinction between the underlying geometric fields and the admissible mechanisms of their evolution is important. Smooth material transport, for example, cannot excite an initially vanishing tensor field by itself. Nor does smooth invertible transport provide a general description of changes in defect topology. Such changes require additional mechanisms beyond the scope of the present formulation.

\subsection{Mechanical questions and contributions}
Spatial arrangement is already known to affect effective properties in heterogeneous materials: statistical microstructure theory relates effective response to correlation functions rather than to constituent volume fractions alone \cite{torquato2002}. The present claim is narrower: a differential-geometric coupling between mesoscopic and microscopic fields provides a constitutive mechanism through which a change of interlevel overlap can change mechanical response. The driving force for this change is obtained from the same internal variational power that governs general structural evolution. The following questions organize the mechanical analysis.

\paragraph{Can redistribution change stiffness at fixed structural content?} Section~\ref{sec:relativephase} gives an exact periodic counterexample to a description based only on selected separate content measures. A relative microscopic translation preserves its separate flux and squared-norm integral while the mesoscopic fields remain fixed. Nevertheless, the mixed derived characteristic changes, and the reaction at the same imposed displacement differs between the two relative configurations. This comparison uses a single constitutive functional, not two independently fitted materials. It isolates the role of relative organization without assuming that the selected measures completely characterize either field. The controlled comparisons in Section~\ref{sec:controlled13104} then distinguish changes in structural amplitudes from changes in relative phase.

\paragraph{Can internal relaxation destabilize an otherwise elastically stiff response?} In Section~\ref{sec:phaseinstability}, relaxation of a relative phase produces a negative equilibrium tangent even though the frozen mechanical stiffness is positive and the phase Hessian is positive on the intermediate branch. The equilibrium is unstable under prescribed dead loading within the restricted two-coordinate model, whereas the phase equilibrium is stable at prescribed deformation. This identifies a specific configurational mechanism for instability at unchanged individual structural content, not a general loss-of-ellipticity criterion or a claim of unrestricted continuum localization.

\paragraph{How does retained internal geometry affect subsequent loading?} The resistance and cyclic calculations in Sections~\ref{sec:fixedresistance} and \ref{sec:classicalcomparison} distinguish retention of relative organization from retention of deformation. A phase-only model demonstrates history-dependent stiffness without requiring a change of individual structural content, whereas the complementary stress-controlled amplitude model demonstrates residual deformation and resistance-controlled sliding. The compatible compliance of the latter is fitted to the theoretical primary-loading benchmark of \cite{p3}, not to experimental measurements. The matched elementary plasticity and damage comparisons clarify the different geometric state description, rather than establish a universal discriminator between inelastic theories.

\paragraph{Can nominal reactions conceal substantial local changes?} Section~\ref{sec:spatial13107} resolves the mechanical corrector in a two-dimensional periodic scalar shear cell while restricting configurational evolution to a global relative translation. At the second imposed loading maximum, redistribution reduces the sampled maximum local shear by 29.38 percent and the mean reaction by 6.74 percent relative to frozen geometry. The differing relative changes motivate attention to local mechanical fields and registered internal geometry in addition to nominal reactions. Spatial, phase and temporal refinement support these results within the restricted numerical model; they do not establish convergence of unrestricted configurational transport.

The distinctive contribution of the present theory lies not in the description of hysteresis, residual deformation, stiffness degradation or mechanical instability as such, since these phenomena are extensively investigated within plasticity, damage mechanics, viscoelasticity and generalized internal-variable theories \cite{simo1998,lemaitre1990,lemaitre1996,mielke}. Rather, the proposed framework establishes an explicit relationship between these mechanical phenomena and the evolution and relative spatial organization of mesoscopic and microscopic internal geometric structures. Advanced plasticity, damage and spatial internal-variable theories enriched with appropriate state and correlation information may describe analogous effects. The formulation is therefore intended as a geometrically motivated alternative and extension of existing constitutive approaches, rather than as their universal replacement.

The theoretical contribution supporting these mechanical results is the integration of admissible material variations with independent multilevel geometric variations, the derivation of configurational driving forces as restrictions of internal variational power, and dissipative constitutive closures consistent with that power. The canonical material Noether identity is distinguished from the projected driving-force construction. Dynamic and thermal balances extend the framework beyond the illustrative isothermal calculations. The reduced examples establish mechanisms under specified constitutive assumptions, not a complete three-dimensional material model or independent experimental validation. Exact reduction to all configurational balances of \cite{p2}, the full simultaneous-frame identity, unrestricted continuum stability and convergence of unrestricted spatial configurational evolution remain open.
The main text develops the geometric foundations, variational forces, configurational identities and dissipative evolution in Sections~\ref{sec:old2}--\ref{sec:old14}, then addresses internal transitions and mechanical memory in Section~\ref{sec:involvement}. Section~\ref{sec:r12} presents the analytical and numerical mechanical results; Section~\ref{sec:old26} discusses their implications and limitations. The appendices retain the essential admissibility, variational and moving-frame identities. Additional derivations and numerical diagnostics are provided separately in the supplementary material.
\section{Geometric and kinematic foundations}\label{sec:old2}
Let $\mathcal B$ be an oriented three-dimensional material manifold and $I$ the time interval. All spatial differential forms below are defined on $\mathcal B$ at fixed time. Internal indices $i,j$ refer to a common orthonormal frame and material indices $A,B$ to reference coordinates. The labels $c,d,s$ distinguish the compatible macroscopic, mesoscopic and microscopic levels, respectively. The symbol $\dd$ denotes the spatial exterior derivative, and $D_k$ the covariant exterior derivative associated with the connection $\omega_k$ ($k=c,d$). A dot denotes differentiation with respect to time in a fixed representation. Rotational forms take values in the skew endomorphisms of the frame space. Wedge products involving these forms include the appropriate index contractions.

\subsection{Compatible macroscopic Cosserat kinematics}
The macroscopic placement and independent physical Cosserat orientation describe ordinary mechanical deformation. Let $X=(X^1,X^2,X^3)$ denote local material coordinates on $\mathcal B$ and $t\in I$ time. The placement $\varphi(X,t)\in\mathbb R^3$ gives the current spatial position of the material point $X$. The rotation $Q_c(X,t)\in SO(3)$ maps components in the local physical Cosserat frame into spatial components; $SO(3)$ is the group of orthogonal three-by-three matrices with determinant one. The inverse $Q_c^{-1}=Q_c^T$ maps spatial components back into that frame. The rotation is independent of the placement and need not coincide with the polar rotation of its deformation gradient. Here $\dd$ differentiates with respect to material position at fixed time: $\dd\varphi=\partial_A\varphi\,\dd X^A$ is the vector-valued deformation-gradient one-form and $\dd Q_c=\partial_A Q_c\,\dd X^A$ is the matrix-valued one-form of spatial variations of orientation, where $\partial_A=\partial/\partial X^A$ and repeated indices are summed. The subscript $c$ denotes the compatible macroscopic level. In this notation a compatible realization is
\begin{equation}
 e_c=Q_c^{-1}\dd\varphi,\qquad \omega_c=Q_c^{-1}\dd Q_c.
\end{equation}
Here $e_c$ is the vector-valued coframe measuring the local deformation in the Cosserat frame, and $\omega_c$ is the skew-matrix-valued connection measuring the material variation of that frame. Local regularity means that $\dd\varphi$ has rank three. Skewness of $\omega_c$ follows by differentiating $Q_c^TQ_c=\mathrm{Id}$, where $\mathrm{Id}$ denotes the identity matrix. For vector-valued forms $z$, $D_cz=\dd z+\omega_c\wedge z$; the wedge includes matrix action on the vector. For matrix-valued tensorial forms $Z$, $D_cZ=\dd Z+[\omega_c,Z]$, with the graded commutator $[A,B]=A\wedge B-(-1)^{\deg A\deg B}B\wedge A$. The exterior derivative of $\dd\varphi$ vanishes, and the Maurer--Cartan identity gives
\begin{equation}
 D_ce_c=0,\qquad \Omega_c=\dd\omega_c+\omega_c\wedge\omega_c=0.
\end{equation}
The first equality states that the compatible torsion $T_c:=D_ce_c$ vanishes; the second states that the compatible curvature $\Omega_c$ vanishes. Both are two-forms. Explicitly, $\dd Q_c^{-1}=-Q_c^{-1}(\dd Q_c)Q_c^{-1}$ implies $\dd e_c=-\omega_c\wedge e_c$ and $\dd\omega_c=-\omega_c\wedge\omega_c$. The compatible connection is determined by the compatible kinematics and frame convention; it is not an additional independent internal field. A local spatial parallel comparison frame can be chosen in which $\omega_c=0$. This is a change of representation, not a restriction of the physical orientation or its kinetic contribution. In such a representation physical rotational information must still be retained in the mechanical variables and constitutive data. The conditions above are local; a global parallel frame is not assumed.

\subsection{Independent mesoscopic geometry}
The mesoscopic coframe $e_d$ and rotational connection $\omega_d$ are independent one-forms. They describe internal translational and rotational geometry rather than another compatible placement. Their torsion and curvature are derived two-forms:
\begin{align}
 T_d^i&=D_de_d^i=\dd e_d^i+\omega_d{}^i{}_j\wedge e_d^j,\\
 \Omega_d&=\dd\omega_d+\omega_d\wedge\omega_d.
\end{align}
These characteristics describe mesoscopic incompatibility. Their definitions imply $D_dT_d=\Omega_d\wedge e_d$ and $D_d\Omega_d=0$. Neither identity prescribes the evolution of the independent fields.

\subsection{Independent microscopic geometry}
At the microscopic level, the vector-valued two-form $T_s$ and rotational two-form $\Omega_s$ are independent fields. In particular, they are not identified with $T_d$ and $\Omega_d$, nor are they assumed to arise from an additional microscopic coframe and connection. Their derived covariant three-forms are
\begin{align}
 S^i&=D_dT_s^i-\Omega_s{}^i{}_j\wedge e_d^j,\\
 R&=D_d\Omega_s.
\end{align}
The first combines the covariant variation of microscopic translational geometry with its interaction with microscopic rotational geometry and the mesoscopic coframe. The second measures the covariant exterior derivative of microscopic rotational geometry. These are geometric characteristics, not independent sources prescribed in advance. In particular, neither is required to vanish. The use of the mesoscopic covariant derivative expresses the geometric relation between the two structural levels.

\begin{table}[htbp]
\centering\small
\begin{tabular}{lll}
\hline
Quantity & Form degree & Status\\ \hline
$e_c,\omega_c$ & 1 & Compatible mechanical kinematics\\
$e_d,\omega_d$ & 1 & Independent mesoscopic fields\\
$T_d,\Omega_d$ & 2 & Derived mesoscopic characteristics\\
$T_s,\Omega_s$ & 2 & Independent microscopic fields\\
$S,R$ & 3 & Derived microscopic characteristics\\ \hline
\end{tabular}
\caption{Geometric fields and derived characteristics on the material manifold.}
\end{table}

\paragraph{Physical interpretation and possible observations.} In a crystalline specialization, $T_d$ and $\Omega_d$ describe translational and rotational incompatibility at the selected mesoscopic resolution. Their fluxes may be related to Burgers and rotational defect content once the internal frame, coarse-graining scale and defect identification are specified. Dark-field X-ray microscopy can resolve individual dislocations and local lattice distortions in crystalline material \cite{jakobsen2019,borgi2025}. Such observations may constrain a reconstruction of mesoscopic geometry, but lattice orientation gradients alone do not determine an independent connection or its curvature. The independent microscopic two-forms $T_s$ and $\Omega_s$ are model descriptors requiring a separate scale-dependent identification; the derived three-forms $S$ and $R$ would then be calculated from reconstructed fields, not directly measured. A relative configurational phase in the examples represents registration between spatial distributions; its interpretation could be tested through cross-correlations of registered observations at different loads. This is a possible identification strategy, not an experimental validation or proof of unique reconstructibility.

\subsection{Configurational evolution and moving frames}
The internal configuration is specified by $(e_d,\omega_d,T_s,\Omega_s)$. General independent variations allow excitation and evolution of these fields; material transformations select particular variations corresponding to redistribution. This distinction concerns admissible variations of the same geometry, not an a priori decomposition into independent physical mechanisms. Smooth invertible redistribution cannot create an initially zero transported tensor field and is not a general mechanism of topology change.

A simultaneous change of orthonormal frame, represented by $g:\mathcal B\to SO(3)$, acts on vector-valued forms by $z'=gz$, on rotational tensorial forms by $Z'=gZg^{-1}$, and on each connection by
\begin{equation}
 \omega_k'=g\omega_kg^{-1}-(\dd g)g^{-1},\qquad k=c,d.
\end{equation}
It follows that $D_k'z'=gD_kz$ and that the derived characteristics transform tensorially in their respective representations. Thus a change of frame alone is not physical configurational evolution. The time-dependent version requires temporal comparison data, as specified in the moving-frame formulation below. In a fixed temporal frame the rates and spacetime identities take the simpler form given in the following section.

\section{Forces and variational formulation}\label{sec:old3}
\label{sec:forces}
\subsection{Constitutive forces and geometric excitations}
The common action is defined using kinetic and stored-energy spatial three-forms $\mathcal K$ and $W$, respectively (energy densities multiplied by the fixed reference volume form). Their difference $\mathcal L$ is the Lagrangian three-form; $\mathcal A$ is the action integrated over the time interval $I$.
\begin{equation}
\mathcal A=\int_I\int_{\mathcal B}(\mathcal K-W)\,dt,
\qquad \LL=\mathcal K-W.
\end{equation}
In the general common rotational frame, the stored energy may depend on $e_c$, $\omega_c$, $e_d$, $\omega_d$, $T_d$, $\Omega_d$, $T_s$, $\Omega_s$, $S$, and $R$. The kinetic energy depends on the six rates: the compatible velocity $\upsilon_c=Q_c^{-1}\dot\varphi$ and angular velocity $\nu_c=Q_c^{-1}\dot Q_c$ (both zero-forms), and, in the fixed temporal frame, $J_d=\dot e_d$, $K_d=\dot\omega_d$ (one-forms), $L_s=\dot T_s$, $N_s=\dot\Omega_s$ (two-forms). It may also depend on the six primary configuration fields. Covariant internal rates in a moving frame are defined in Appendix~\ref{sec:old13}. Direct dependence on connection coefficients must respect simultaneous local rotational covariance, and is permitted only through jointly covariant combinations or covariant derived characteristics. No separate relative-connection constitutive variable is postulated. The partial derivatives with respect to the compatible connection below are evaluated before restricting its variation to compatible kinematics. No additive separation of energies is imposed. Applied and dissipative virtual work can be added, but are omitted in the following conservative bulk calculation.

Writing $\delta W=\delta W_c+\delta W_d+\delta W_s$, the stored-energy variation, with the rotational normalization of Ref.~\cite{p3}, is
\begin{align}
\delta W_c={}&-\delta e_c^i\wedge\Sigma_{ci}-\tfrac12\delta\omega_c{}^i{}_j\wedge M_c{}^j{}_i,\\
\delta W_d={}&-\delta e_d^i\wedge\Sigma_{di}-\tfrac12\delta\omega_d{}^i{}_j\wedge M_d{}^j{}_i\notag\\
&+\delta T_d^i\wedge H_i+\tfrac12\delta\Omega_d{}^i{}_j\wedge O^j{}_i,\\
\delta W_s={}&\delta T_s^i\wedge A_i+\tfrac12\delta\Omega_s{}^i{}_j\wedge B^j{}_i\notag\\
&+U_i\delta S^i+\tfrac12 V^j{}_i\delta R^i{}_j.
\end{align}
Here $\Sigma_{ci},\Sigma_{di}$ are compatible and mesoscopic force stresses, and $M_c{}^j{}_i,M_d{}^j{}_i$ their couple stresses (all two-forms). The mesoscopic torsion and curvature excitations $H_i,O^j{}_i$ are one-forms. The microscopic excitations $A_i,B^j{}_i$ are conjugate to $T_s,\Omega_s$ and are one-forms; $U_i,V^j{}_i$ are conjugate to $S,R$ and are zero-forms. The symbol $\delta$ denotes an admissible first variation. These are partial constitutive derivatives, not Euler--Lagrange residuals. The rotational pairings throughout use a factor $1/2$.

\subsection{Kinematic variations and force pairings}
The signs in the constitutive definitions are conventions inherited from the parent formulation. In particular, the force stress is the negative stored-energy derivative with respect to the corresponding coframe. The actual work-conjugate coefficients in the variation of the action also include direct configuration derivatives of the kinetic energy. The form degrees of the conjugates are complementary to those of their arguments, so each contraction is a three-form. The distinction between partial constitutive derivatives and bulk variational covectors is essential because the derived geometric characteristics cannot be varied independently.
The exact induced variations are
\begin{align}
\delta T_d&=D_d\delta e_d+\delta\omega_d\wedge e_d,\\
\delta\Omega_d&=D_d\delta\omega_d,\\
\delta S&=D_d\delta T_s+\delta\omega_d\wedge T_s-\delta\Omega_s\wedge e_d-\Omega_s\wedge\delta e_d,\\
\delta R&=D_d\delta\Omega_s+[\delta\omega_d,\Omega_s].
\end{align}

\subsection{Internal energetic driving forces}\label{sec:internalforces}
Write $D=D_d$, $e=e_d$, $T=T_d$, and $\Omega=\Omega_d$ in this subsection. In the following product rule $q$ is a field of form degree $p$ and $G$ a complementary excitation of degree $2-p$; this local notation does not denote the dynamic driving residual introduced later. The preceding exact variations and the product rule
\begin{equation}
 D\delta q\wedge G=d(\delta q\wedge G)+(-1)^{p+1}\delta q\wedge DG,\qquad p=\deg q,
\end{equation}
(with all internal indices contracted) give the effective stored-energy covectors
\begin{align}
\mathcal E_{ei}&=-\Sigma_{di}+DH_i-U_j\Omega_s{}^j{}_i,\\
\mathcal E_\omega{}^j{}_i&=-M_d{}^j{}_i+DO^j{}_i+e^j\wedge H_i-e^i\wedge H_j\notag\\
&\quad+T_s^jU_i-T_s^iU_j+[\Omega_s,V]^j{}_i,\\
\mathcal E_{Ti}&=A_i-DU_i,\\
\mathcal E_\Omega{}^j{}_i&=B^j{}_i-DV^j{}_i-e^jU_i+e^iU_j.
\end{align}
The first two are two-forms and the last two one-forms. For a skew variation, contraction with a matrix equals contraction with its skew part. In the convention $\frac12\delta\omega^i{}_j\wedge G^j{}_i$, the term $\delta\omega^i{}_j\wedge e^j\wedge H_i$ therefore yields $e^j\wedge H_i-e^i\wedge H_j$ in $G^j{}_i$. The same reasoning applies to $T_s^jU_i$ and $-e^jU_i$. Graded cyclicity of the trace gives
\begin{equation}
\operatorname{tr}(V[\delta\omega,\Omega_s])=\operatorname{tr}(\delta\omega\wedge[\Omega_s,V]),
\end{equation}
with no additional sign because $\deg\Omega_s=2$ and $\deg V=0$. This verifies the commutator contribution. The full internal energy variation is the bulk pairing of these covectors plus $\int_{\partial\mathcal B}\beta_W$, where
\begin{align}
\beta_W(\delta q)={}&\delta e^i\wedge H_i+\tfrac12\delta\omega^i{}_j\wedge O^j{}_i\notag\\
&+U_i\delta T_s^i+\tfrac12 V^j{}_i\delta\Omega_s{}^i{}_j.
\end{align}
The pullback to the boundary is understood. The corresponding internal spatial action boundary term is $-\beta_W$ when the kinetic energy has no spatial derivatives of the primary internal fields. In particular the positive sign of every stored-energy boundary term is independent of the degree of the varied field. 
The internal energetic driving covector is the negative of the bulk stored-energy covector. Thus, for instance, the force conjugate to independent microscopic translational variation is $F_T=-A+D_dU$, not $A$ alone. The interaction terms containing $U$ and $V$ in the mesoscopic equations arise from the dependence of $S$ and $R$ on the mesoscopic geometry. They are not separately prescribed loads.

\subsection{Kinetic energy and compatible mechanical variations}
In the local physical Cosserat representation of Section~\ref{sec:old2} put $u=Q_c^{-1}\delta\varphi$, $\theta=Q_c^{-1}\delta Q_c$, $\upsilon_c=Q_c^{-1}\dot\varphi$, and $\nu_c=Q_c^{-1}\dot Q_c$. Here $\theta$ and $\nu_c$ are skew zero-forms. Varying the compatible definitions gives
\begin{align}
 \delta e_c&=D_cu-\theta e_c,&\delta\omega_c&=D_c\theta,\\
 \delta\upsilon_c&=\partial_tu+\nu_cu-\theta\upsilon_c,&
 \delta\nu_c&=\partial_t\theta+[\nu_c,\theta].
\end{align}
The two compatible spatial fields therefore cannot be varied as independent connection and coframe variables. In the fixed temporal representation of the internal fields, the internal rate variations are $\delta\dot q=\partial_t\delta q$, where $q=(e_d,\omega_d,T_s,\Omega_s)$. The physical macroscopic angular velocity is not an independent temporal comparison connection for the internal variables.

Define the macroscopic momenta $p_i$ and $j^j{}_i$ by the rate contribution $\delta\upsilon_c^i p_i+\tfrac12\delta\nu_c{}^i{}_j j^j{}_i$ to $\delta\mathcal K$. Both are three-forms. Let $P^d,Q_d,\Pi,\Xi$ denote the momenta conjugate to $J_d,K_d,L_s,N_s$, respectively. The first two are two-forms and the last two one-forms. They are defined by the rate contribution
\begin{align}
 \delta\mathcal K_{\rm int,rate}={}&\delta J_d^i\wedge P_i^d+\tfrac12\delta K_d{}^i{}_j\wedge Q_d{}^j{}_i\notag\\
 &+\delta L_s^i\wedge\Pi_i+\tfrac12\delta N_s{}^i{}_j\wedge\Xi^j{}_i.
\end{align}
The kinetic energy may depend jointly on all rates and primary configuration fields; no diagonal inertia is required. In the first-order specialization used here, it has no additional dependence on spatial derivatives of primary internal fields. Higher-gradient kinetic energies require additional boundary and bulk terms.

\subsection{Variational principle and mechanical balances}\label{sec:macrobalances}
The Lagrange--d'Alembert principle is $\delta\mathcal A+\int_I\mathcal P_{\rm ext}(\delta)\,dt-\int_I\mathcal P_{\rm res}(\delta)\,dt=0$, with variations vanishing at temporal endpoints. The two virtual powers are linear in the variations at fixed state and rate. Resistance is written on the opposite side of the applied driving force, so its power on the actual motion is nonnegative for a dissipative closure.

The applied virtual power may be decomposed according to the independent kinematic variations:
\begin{equation}
 \mathcal P_{\rm ext}(\delta)=\mathcal P_c(u,\theta)+\mathcal P_d(\delta e_d,\delta\omega_d)+\mathcal P_s(\delta T_s,\delta\Omega_s).
\end{equation}
Each functional includes its prescribed bulk and boundary work. For the principal mechanical loading considered here, $\mathcal P_d=\mathcal P_s=0$; only the compatible macroscopic motion receives directly applied mechanical work. This loading assumption does not set the internal energetic forces $F_q=-\mathcal E_q$ to zero. Mixed constitutive derivatives allow compatible deformation to drive internal evolution, and the evolving geometry in turn modifies the macroscopic force and moment reactions. Direct external excitation of internal fields remains admissible in the general formulation. In particular, the absence of applied internal boundary work imposes homogeneous natural conditions only on those internal traces that are freely variable; prescribed traces need not satisfy such conditions.

Let $\tau_i=\Sigma_{ci}+\mathcal K_{e_ci}$ and $m^j{}_i=M_c{}^j{}_i+\mathcal K_{\omega_c}{}^j{}_i$, where the kinetic partial derivatives use the positive variation pairing and the same rotational normalization as above. In the local Cosserat representation the macroscopic first variation of the action density has spatial boundary form
\begin{equation}
 \beta_c(u,\theta)=u^i\tau_i+\tfrac12\theta^i{}_j m^j{}_i.
\end{equation}
The temporal boundary form is $u^ip_i+\tfrac12\theta^i{}_j j^j{}_i$. Integration by parts in space and time yields the bulk coefficients
\begin{align}
 G_{ci}&=-D_c\tau_i-\nabla_t^c p_i,\\
 G_{c\theta}{}^j{}_i&=-D_c m^j{}_i-\nabla_t^c j^j{}_i\notag\\
 &\quad-e_c^j\wedge\tau_i+e_c^i\wedge\tau_j
 -\upsilon_c^j p_i+\upsilon_c^i p_j.
\end{align}
Here $\nabla_t^c$ is the covariant temporal derivative in the dual or rotational representation as appropriate. For example, the last two terms follow from $-\theta^i{}_j\upsilon_c^j p_i$ by skew projection; they are not extra independent moments. With applied and resistant bulk coefficients $b_c,b_\theta$ and $h_c,h_\theta$ in the same pairing, the equations are $G_c+b_c=h_c$ and $G_{c\theta}+b_\theta=h_\theta$. The displayed formulas assume no explicit placement or orientation dependence beyond the stated kinematic arguments in the chosen representation. Additional background couplings must be varied if present.

\subsection{Internal governing equations and boundary power}
At fixed temporal frame write $c_q$ for the direct configuration derivative of $\mathcal K$ at fixed rates and $p_q$ for the internal momenta above. With the complementary bulk pairing (including $1/2$ for skew variables), the independent internal equations are
\begin{equation}
 c_q-\mathcal E_q-\partial_t p_q+F_{{\rm ext},q}=F_{{\rm res},q}.
\end{equation}
Here $\mathcal E_q$ denotes the stored-energy covectors of Section~\ref{sec:internalforces}. In a time-dependent frame the temporal derivatives must be replaced by the corresponding covariant variations; prescribed comparison data are not independent physical inertia. The independent equations do not impose an extra configurational equation for a variation that is already in their admissible tangent space.

The spatial boundary form of the conservative action is $\beta_c-\beta_W$. Hence if the external boundary virtual work is $\int_{\partial\mathcal B}t(\delta)$ and no resistant boundary term is prescribed, the natural boundary relation on free variations is $t(\delta)=\beta_W(\delta q)-\beta_c(u,\theta)$ after pullback to the boundary. Essential boundary conditions instead restrict the corresponding variations. Evaluating the external boundary work on the actual mechanical and internal rates gives its power; signs must not be inferred by treating the action boundary coefficient as the applied traction. These statements hold for the first-order fixed-frame formulation and do not require all traces to be independently free.

\subsection{Configurational driving forces}
For an admissible internal material variation $\delta_vq=\mathcal T_qv$ at fixed macroscopic configuration, define $F_q=-\mathcal E_q$. The configurational virtual work in the bulk is $\langle F_q,\mathcal T_qv\rangle$, with integration and the rotational weights understood. The projected energetic force is $f=\mathcal T_q^*F$, with the adjoint defined on the specified spatial boundary class. In dynamics the corresponding projection is of the full internal residual, including inertia and applied forces. The resulting projected equation is a restriction of the independent equations when those equations hold on all internal variations. It becomes a reduced evolution law only after specifying a constitutive mobility or admissibility restriction. The material transformations and their boundary terms are developed in the following sections.
\subsection{Spacetime kinematic identities}
On $I\times\mathcal B$, adopt the fixed temporal frame of Ref.~\cite{p3} and purely spatial primary internal forms. With $\widehat d=d+dt\wedge\partial_t$, set
\begin{align}
J_d&=\dot e_d,& K_d&=\dot\omega_d,& L_s&=\dot T_s,& N_s&=\dot\Omega_s,\\
\widehat T_d&=T_d+dt\wedge J_d,&\widehat\Omega_d&=\Omega_d+dt\wedge K_d,\\
\widehat S&=S+dt\wedge L_s,&\widehat R&=R+dt\wedge N_s.
\end{align}
The spacetime Bianchi identities are
\begin{align}
\widehat D_d\widehat T_d&=\widehat\Omega_d\wedge e_d,&\widehat D_d\widehat\Omega_d&=0,\\
\widehat D_d\widehat S&=\widehat\Omega_d\wedge T_s-\widehat R\wedge e_d-\Omega_s\wedge\widehat T_d,\\
\widehat D_d\widehat R&=[\widehat\Omega_d,\Omega_s].
\end{align}
Here brackets denote graded matrix commutators. Their temporal components yield
\begin{align}
\dot T_d&=D_dJ_d+K_d\wedge e_d, &\dot\Omega_d&=D_dK_d,\\
\dot S&=D_dL_s+K_d\wedge T_s-N_s\wedge e_d-\Omega_s\wedge J_d,\\
\dot R&=D_dN_s+[K_d,\Omega_s].
\end{align}
These are kinematic identities, not independent kinetic laws. The moving-frame formulation below introduces prescribed temporal comparison data for covariance, not additional independent physical degrees of freedom.
\section{Configurational forces and Noether balances}\label{sec:old4}
The purpose of this section is to distinguish the forces driving internal redistribution from the material currents associated with symmetries of the full action. Both are consequences of the variational structure in Section~\ref{sec:forces}; neither constitutes an additional evolution law without a constitutive closure.
\subsection{Admissible internal material transformations}
Let $q=(e_d,\omega_d,T_s,\Omega_s)$ denote the internal configuration, and let $v=v^A\partial_A$ be a smooth material vector field generating the positive pullback convention. The contraction $\ii_v$ inserts $v$ into the first argument of a differential form, lowering its degree by one. The symbol $\mathcal T_q$ denotes the linear map from generators $v$ to the four internal variations displayed below, at fixed $q$. For a material vector field $v$, define the covariant Lie derivative on tensorial forms by $\mathcal L_v^{\omega_d}=\ii_v D_d+D_d\ii_v$. Consider the virtual internal redistribution at fixed macroscopic fields, using a common generator for both internal levels:
\begin{align}
\delta_v e_d&=\mathcal L_v^{\omega_d}e_d,&\delta_v\omega_d&=\ii_v\Omega_d,\\
\delta_v T_s&=\mathcal L_v^{\omega_d}T_s,&\delta_v\Omega_s&=\mathcal L_v^{\omega_d}\Omega_s.
\end{align}
The connection transformation is an ordinary material Lie derivative supplemented by a compensating frame transformation, since $\mathcal L_v\omega_d=\ii_v\Omega_d+D_d(\ii_v\omega_d)$. For common transformations of these internal fields the derived tensorial characteristics transform covariantly. A shared physical frame coupling to the macroscopic fields must be checked separately; holding those fields fixed is a virtual choice, not a symmetry assumption.

For $v=\epsilon(X,t)E_A$, with time-independent material generator $E_A$, write $\delta_vq=\epsilon a_q+d\epsilon\wedge b_q$, with
\begin{align}
a_e&=\mathcal L_{E_A}^{\omega_d}e_d,&b_e&=\ii_{E_A}e_d,\\
a_\omega&=\ii_{E_A}\Omega_d,&b_\omega&=0,\\
a_T&=\mathcal L_{E_A}^{\omega_d}T_s,&b_T&=\ii_{E_A}T_s,\\
a_\Omega&=\mathcal L_{E_A}^{\omega_d}\Omega_s,&b_\Omega&=\ii_{E_A}\Omega_s.
\end{align}
The zero in the connection row is a consequence of the chosen gauge-compensated variation, not a statement that connection momentum vanishes.

\subsection{Configurational driving forces and energetic boundary power}
Let $F=-\mathcal E$ denote the four bulk energetic covectors of Section~\ref{sec:internalforces}, and write $D=D_d$ in this subsection. The sign convention for $v$ is the positive pullback variation specified above. Using the covariant Cartan formula and the graded product rule, one obtains
\begin{align}
f(v)={}&(\ii_vT_d^i)\wedge F_{ei}-(\ii_ve_d^i)DF_{ei}\notag\\
 &+\tfrac12(\ii_v\Omega_d{}^i{}_j)\wedge F_\omega{}^j{}_i\notag\\
 &+(\ii_vDT_s^i)\wedge F_{Ti}+(\ii_vT_s^i)\wedge DF_{Ti}\notag\\
 &+\tfrac12(\ii_vD\Omega_s{}^i{}_j)\wedge F_\Omega{}^j{}_i\notag\\
 &+\tfrac12(\ii_v\Omega_s{}^i{}_j)\wedge DF_\Omega{}^j{}_i.
\end{align}
Each term is a spatial three-form linear in $v$; equivalently $f(v)=f_Av^A$ in a material basis. The sign difference between the coframe and microscopic rows follows from $\deg q=1$ and $2$, respectively. In fact
\[
\int_{\mathcal B}(\mathcal L_v^Dq)\wedge F_q
=\int_{\mathcal B}\big[(\ii_vDq)\wedge F_q+(-1)^{\deg q}(\ii_vq)\wedge DF_q\big]
+\int_{\partial\mathcal B}(\ii_vq)\wedge F_q,
\]
with contracted indices and the rotational weight where appropriate. The connection row has no derivative of $v$ for the compensated variation. Thus $f=\mathcal T_q^*F$ is the bulk adjoint. In particular the identities $DT_s=S+\Omega_s\wedge e_d$ and $D\Omega_s=R$ expose the microscopic contributions without postulating additional forces.

For noncompact variations the complete internal stored-energy restriction is
\begin{align}
\delta_v E&=-\int_{\mathcal B} f(v)+\int_{\partial\mathcal B}\beta_{\rm int}(v),\\
\beta_{\rm int}(v)&=\beta_W(\delta_v q)+(\ii_ve_d^i)\mathcal E_{ei}\notag\\
&\quad+(\ii_v T_s^i)\wedge\mathcal E_{Ti}+\tfrac12(\ii_v\Omega_s{}^i{}_j)\wedge\mathcal E_\Omega{}^j{}_i.
\end{align}
The trace of $\beta_W$ was derived in Section~\ref{sec:internalforces}. This is a boundary virtual-work functional and can contain derivatives of $v$; it is not in general a traction multiplying $v$ alone. The associated negative energy variation changes both signs. Natural boundary conditions follow from the actual admissible variations and external virtual work. For a comparison-connection variation an additional connection contraction may occur. In particular, $f=0$ at unrestricted energetic stationarity, but the vanishing of $f$ alone does not imply $F=0$.

The sign of the energetic projection can also be checked without invoking a material symmetry. Let $F_q=-\mathcal E_q$ and define the two-form
\begin{align}
 B_F(v)={}&(\ii_ve_d^i)F_{ei}+(\ii_vT_s^i)\wedge F_{Ti}\notag\\
 &+\tfrac12(\ii_v\Omega_s{}^i{}_j)\wedge F_\Omega{}^j{}_i.
\end{align}
Then $\langle F,\mathcal T_qv\rangle=\int_{\mathcal B}f(v)+\int_{\partial\mathcal B}B_F(v)$, and $\beta_{\rm int}=\beta_W-B_F$. Thus the negative energy variation equals the bulk configurational work plus the boundary functional $B_F-\beta_W$. Even if the direct external internal work vanishes, this bulk driving force need not vanish during evolution. In the fixed temporal frame the conservative residual $G=c_q-\mathcal E_q-\partial_t p_q$ replaces $F$ in the projected dynamical bulk equation; the applied and resistant internal residuals are projected using the same operator. The resulting relation is not an additional independent force balance when the unrestricted internal balances already hold.

\subsection{Canonical material translation identity}
In a fixed Cartesian material chart let $q^\alpha$ denote local independent field components (including placement and local coordinates for the Cosserat rotation), with a first-order Lagrangian $\mathcal L(q,q_{,a},\dot q;X)$ per coordinate volume. Put
\begin{align}
 p_\alpha&=\mathcal L_{\dot q^\alpha}, & h^a_\alpha&=\mathcal L_{q^\alpha_{,a}},\\
 E_\alpha&=\mathcal L_{q^\alpha}-\partial_a h^a_\alpha-\partial_t p_\alpha,\\
 s^a{}_A&=h^a_\alpha\partial_A q^\alpha-\delta^a_A\mathcal L,& j_A&=p_\alpha\partial_A q^\alpha.
\end{align}
Direct differentiation, using equality of mixed partial derivatives, gives the off-shell identity
\begin{equation}
 \partial_a s^a{}_A+\partial_t j_A=-E_\alpha\partial_A q^\alpha-\mathcal L_{X^A}^{\rm explicit}.
\end{equation}
With the sign convention of Section~\ref{sec:macrobalances}, an applied coordinate bulk force $b_\alpha$ and resistant force $h_\alpha^{\rm res}$ give $E_\alpha+b_\alpha=h_\alpha^{\rm res}$. Accordingly the on-shell source is $(b_\alpha-h_\alpha^{\rm res})\partial_Aq^\alpha-\mathcal L_{X^A}^{\rm explicit}$. This formula uses ordinary simultaneous material translations of the complete coordinate fields, not the fixed-macroscopic compensated internal redistribution. This includes the contributions of all independent fields and of configuration-dependent inertia through the full derivatives of $\mathcal L$. Fixed background data with spatial variation enter the explicit derivative. For materially homogeneous conservative solutions the right side vanishes. This coordinate identity is not a claim of arbitrary local material symmetry or an additional independent evolution equation. For comparison, its orbital rotational consequence is
\begin{align}
 m^a{}_{AB}&=X_A s^a{}_B-X_B s^a{}_A,\
 j_{AB}&=X_A j_B-X_B j_A,\\
 \partial_a m^a{}_{AB}+\partial_t j_{AB}&=X_A r_B-X_B r_A+s^A{}_B-s^B{}_A,
\end{align}
where $r_A$ denotes the right side of the translation identity. Intrinsic rotation terms for material tensor components and background rotations are not included in this orbital identity. The full covariant moment balance remains open.

\subsection{Material rotations in a fixed Cartesian reference chart}
For the first-order coordinate Lagrangian of the preceding translation subsection, write $h^a_\alpha=\partial\mathcal L/\partial q^\alpha_{,a}$ and $p_\alpha=\partial\mathcal L/\partial\dot q^\alpha$. With $J_{AB}=X_A\partial_B-X_B\partial_A$, a material $p$-form has Lie derivative $J_{AB}^a\partial_a q+\mathcal I_{AB}q$, where
\begin{equation}
 (\mathcal I_{AB}q)_{a_1\ldots a_p}=\sum_r(\delta_{a_r A}q_{a_1\ldots B\ldots a_p}-\delta_{a_r B}q_{a_1\ldots A\ldots a_p}).
\end{equation}
For ordinary pullbacks in this fixed frame the canonical moment currents are
\begin{align}
 \mathcal M^a_{AB}&=X_As^a{}_B-X_Bs^a{}_A+h^a_\alpha(\mathcal I_{AB}q)^\alpha,\\
 \mathcal J_{AB}&=X_Aj_B-X_Bj_A+p_\alpha(\mathcal I_{AB}q)^\alpha.
\end{align}
The intrinsic terms include the one- and two-form internal variables. For example the spatial internal intrinsic current is
\begin{align}
 -(&\mathcal I_{AB}e_d^i)\wedge H_i-\tfrac12(\mathcal I_{AB}\omega_d{}^i{}_j)\wedge O^j{}_i\notag\\
 &-U_i\mathcal I_{AB}T_s^i-\tfrac12 V^j{}_i\mathcal I_{AB}\Omega_s{}^i{}_j,
\end{align}
when the kinetic energy has no additional configuration-gradient terms. The temporal term is $\Psi_{\rm int}(\mathcal I_{AB}q)$. Under material rotational symmetry, including the required symmetry of the background data, the total on-shell canonical current has zero divergence. If translation symmetry also holds, the divergence of the intrinsic current equals $-s^A{}_B+s^B{}_A$. The orbital contribution already contains the coordinate factors; adding the orbital coupling again to the total divergence would double count it. These fixed-chart formulas do not establish a fully covariant current or the published source in Ref.~\cite{p2}. Higher-gradient energies require the corresponding higher-order canonical boundary form.

\subsection{Projection theorem and relation to the canonical identity}
\textbf{Proposition.} Let the fields be smooth on an oriented material region with smooth boundary, and let $E=\int_{\mathcal B}W$ be the stored-energy functional with the macroscopic configuration and all prescribed data fixed. Assume the first-order constitutive dependence of Section~\ref{sec:forces}, the rotational pairing with weight $1/2$, and the common compensated internal variation of Section~\ref{sec:old4}. For compactly supported smooth generators $v$, the restricted negative first variation is
\begin{equation}
 -\delta_v E=\int_{\mathcal B} (\mathcal T_q^*F)(v),\qquad F=-\mathcal E_q.
\end{equation}
Here $\mathcal E_q$ denotes the bulk Euler covector of the stored energy and $\mathcal T_q^*$ the formal adjoint with respect to the contracted spatial form pairing. For general smooth admissible generators, the additional contribution to the negative energy variation is $\int_{\partial\mathcal B}(B_F(v)-\beta_W(\mathcal T_qv))$. Unrestricted energetic stationarity implies the vanishing of the bulk projection; its converse is not implied. In a fixed Cartesian chart with a first-order full Lagrangian, the canonical translation identity is a separate off-shell identity. In particular its on-shell conservation under material homogeneity and conservative dynamics does not require the internal energetic covector to vanish.

\textit{Proof.} The internal first variation is $\delta E=\langle\mathcal E_q,\delta q\rangle+\int_{\partial\mathcal B}\beta_W(\delta q)$. Substitute $\delta q=\mathcal T_qv$. For each tensorial field of degree $p$, the graded product rule gives
\begin{equation}
 D_d(\ii_v q)\wedge F_q=\dd((\ii_v q)\wedge F_q)+(-1)^p(\ii_v q)\wedge D_dF_q,
\end{equation}
with internal indices contracted. The compensated connection row is algebraic in $v$ and requires no integration by parts. Summing with the rotational weights and applying Stokes' theorem gives exactly the bulk expression $f$ and boundary two-form $B_F$ above. Compact support eliminates both boundary contributions. Thus $F=0$ implies $f=0$; the reverse would require injectivity of the adjoint on the relevant covectors, which is not assumed. The statement extends to the fixed-frame dynamic bulk residual by linearity of the same adjoint, provided its boundary work is retained and the temporal endpoints are fixed.

For the canonical identity use independent coordinate components $q^\alpha$ of the complete system, not merely the internal tuple $q$. Differentiation of $s^a{}_A$ and $j_A$ gives
\begin{align}
\partial_a s^a{}_A+\partial_t j_A
&=(\partial_a h^a_\alpha+\partial_t p_\alpha)\partial_A q^\alpha
+h^a_\alpha\partial_A\partial_a q^\alpha
+p_\alpha\partial_A\dot q^\alpha-\partial_A\mathcal L\notag\\
&=-E_\alpha\partial_A q^\alpha-\mathcal L_{X^A}^{\rm explicit}.
\end{align}
The second line uses the chain rule for the complete Lagrangian and commuting coordinate derivatives. More explicitly, the ordinary simultaneous translation has internal tangent $\mathcal L_{E_A}q$, whereas its compensated internal part is $\mathcal T_q E_A$. Put $\lambda=\ii_{E_A}\omega_d$. Their difference is the internal tuple $(-\lambda e_d,D_d\lambda,-\lambda T_s,-[\lambda,\Omega_s])$. This follows from the covariant Cartan formula for tensorial forms and the ordinary connection Lie derivative. The ordinary translation also varies the macroscopic fields and, where appropriate, the background data. Thus its full Euler pairing cannot in general be identified with $f(E_A)$; even for the compensated part the local pairing differs from $f(E_A)$ by the spatial derivative of the boundary two-form. On shell the canonical source is the applied minus resistant force pairing and the explicit material derivative, as above. This proves the claimed relationship and distinction. $\square$

The result is a fixed-frame variational projection theorem, not a new independent balance or a proof of unrestricted simultaneous-frame covariance. Relative transport generators may be treated by the same adjoint argument on their own admissible variation space, provided their induced geometric variations and boundary terms are used.

\subsection{Independence and mesoscopic reduction}\label{sec:old7}
The restricted identity above follows from the independent internal Euler--Lagrange equations when their residuals vanish, so it cannot itself be asserted to be a new independent redistribution law. External and dissipative virtual work would add corresponding localized terms. A simultaneous material symmetry of the full Lagrangian must also account for the macroscopic variables, background data, frame transformations and the density term. For time-independent material symmetry, $\delta_v\LL=d(\ii_v\LL)$ when all relevant data transform; time-dependent localization adds rate terms. One must distinguish this symmetry calculation from physical internal redistribution relative to fixed material data.

The mesoscopic reduction is obtained by suppressing the independent microscopic fields and their constitutive contributions, and restricting the remaining action, rates and admissible variations to those of the mesoscopic model. The direct comparison with the supplied journal pre-proof of Ref.~\cite{p2}, especially Eqs.~(33)--(39), (53)--(61) and Appendices A and B, is given in Appendix~\ref{sec:mesoaudit}. The independent mesoscopic bulk balances agree with the form of Eqs.~(38)--(39) after interpreting the defect excitations as stored-energy derivatives and applying the skew projection with consistent normalization. This interpretation differs from the literal Lagrangian-conjugate definitions in Eqs.~(33)--(36). The fixed-frame canonical material identities are derived independently here; they do not imply the particular split-current source reported in Ref.~\cite{p2}. In particular, the restricted internal driving force is not identified with the source of the total canonical material balance. The current and sign qualifications in Appendix~\ref{sec:mesoaudit} are necessary for a mathematically consistent comparison.
\subsection{Reciprocal mechanical influence and scope}\label{sec:old8}
The common constitutive energy provides a direct coupling to macroscopic mechanics: $\Sigma_{ci}=-\partial W/\partial e_c^i$. In fixed local conventions the chain rule yields contributions to $\dot\Sigma_{ci}$ from mixed constitutive derivatives with respect to $e_d,\omega_d,T_s,\Omega_s$ and the derived characteristics. Corresponding terms occur in couple stresses and configuration-dependent inertia. Thus redistribution may alter the subsequent mechanical response even at fixed macroscopic configuration. Actual irreversibility or residual strain requires suitable constitutive dynamics or admissibility, and is not established by the Noether identity alone.

The preceding identities concern fixed-frame first-order constitutive laws. The appendices retain the moving-frame and mesoscopic sign and degree comparisons. The detailed localized stored-energy and dynamic momentum derivations are in the supplementary document, Sections 4.1--4.2. Exact reduction to the published mesoscopic balances requires matching the fields, conventions, admissible variations, boundary work and inertial terms; suppression of the microscopic fields alone is insufficient. In particular, the canonical current of the full system and the fixed-macroscopic internal redistribution current describe different virtual transformations.

\section{Constitutive evolution and thermodynamic foundations}\label{sec:old14}
\subsection{Free energy and entropy}
Let $\mu$ be a fixed positive reference volume form and write the free-energy three-form as $\Psi=\psi\mu$, where $\psi=\psi(\mathcal Z,\Theta)$, $\Theta>0$ is absolute temperature, and $\mathcal Z$ denotes the geometric arguments of $W$ in Section~\ref{sec:forces}. No additive separation between structural levels is required. Internal energy $u=\psi+\Theta\mathfrak s$ and entropy $\mathfrak s$ are densities per unit reference volume. The force and excitation definitions of Section~\ref{sec:forces} apply to $\Psi$ at fixed temperature, with the same signs and rotational weights. The conservative action at prescribed constant temperature is obtained by replacing $W$ by $\Psi$; a varying temperature is governed by the thermal balance, not by stationarity with respect to temperature.

\subsection{Energy balance and entropy inequality}
In a fixed material frame, let $\mathcal P$ be the internal power density after subtracting inertial power, including the higher-order mechanical power associated with the geometric gradients. Let $h$ be the referential heat flux and $Q$ the heat supply per unit reference volume. With classical entropy flux $h/\Theta$ and no additional entropy flux, the balances are
\begin{align}
 \dot u&=\mathcal P-\operatorname{Div}h+Q,\\
 \dot{\mathfrak s}&\geq-\operatorname{Div}(h/\Theta)+Q/\Theta.
\end{align}
Substitution of $u=\psi+\Theta\mathfrak s$ gives
\begin{equation}
 \mathcal P-\dot\psi-\mathfrak s\dot\Theta-h\cdot\nabla_X\Theta/\Theta\geq0.
\end{equation}
Assuming no independent dissipative term proportional to the unrestricted temperature rate, the constitutive entropy is $\mathfrak s=-\psi_{,\Theta}$. Hence the mechanical and thermal contributions are $\mathcal D_m=\mathcal P-\psi_{,\mathcal Z}\cdot\dot{\mathcal Z}$ and $-h\cdot\nabla_X\Theta/\Theta$, respectively. The geometric contraction includes the exterior-form pairings divided by $\mu$. Fourier conduction $h=-\mathbf K\nabla_X\Theta$, with symmetric positive semidefinite $\mathbf K$, ensures nonnegative thermal dissipation. Mechanical boundary power must include the geometric boundary terms of Section~\ref{sec:internalforces}; it is not part of the heat flux.

\subsection{Thermal balance and configurational dissipation}
For twice differentiable free energy define the heat capacity at fixed geometry by $c_{\mathcal Z}=-\Theta\psi_{,\Theta\Theta}>0$. The energy equation and entropy relation imply
\begin{equation}
 c_{\mathcal Z}\dot\Theta=\mathcal D_m+\Theta\psi_{,\Theta\mathcal Z}\cdot\dot{\mathcal Z}-\operatorname{Div}h+Q.
\end{equation}
The first term represents mechanical dissipation and the second reversible thermomechanical coupling. This equation assumes that all irreversible mechanical power not stored in the stated internal energy is converted to heat; additional energy storage variables would require a revised closure. Initial temperature and either prescribed temperature or outward heat flux on complementary boundary portions are required. At prescribed uniform temperature $\Theta_0$, the heat supply and boundary exchange must maintain the constraint; isothermal evolution need not be adiabatic.

\subsection{Structural and configurational mobility}
Use $F=-\mathcal E_\Psi$ for the energetic driving covector and $G=\mathcal K_q+F+F_{\rm ext}-\partial_t p$ for the dynamic residual, in the fixed-frame conventions of Section~\ref{sec:forces}. Here $q$ is the internal tuple, $\mathcal K_q$ is the direct configuration derivative at fixed rates, $p$ the tuple of internal momenta, and $F_{\rm ext}$ the applied bulk internal covector. The operator $\mathbb M_0$ maps internal covectors to structural rates and $\mathbb M_v$ maps configurational covectors to material vector fields. The bracket $\langle\cdot,\cdot\rangle$ denotes the integrated power pairing, not a pointwise product. The rate law is
\begin{align}
 \dot q&=\mathbb M_0G+\mathcal T_qv,\\
 v&=\mathbb M_v\mathcal T_q^*G.
\end{align}
The operators may depend on state and temperature and are self-adjoint and nonnegative in the corresponding power pairings. Under adjoint-compatible boundary conditions the integrated internal dissipation is
\begin{equation}
 \langle G,\dot q\rangle=\langle G,\mathbb M_0G\rangle+\langle\mathcal T_q^*G,\mathbb M_v\mathcal T_q^*G\rangle\geq0.
\end{equation}
This is an integrated assertion: nonlocal mobility or transport adjoints may redistribute power through boundary and divergence terms. To use it as a local heat source requires a local dissipative closure and consistent identification of the associated mechanical energy flux; an integrated inequality alone does not prove a pointwise entropy inequality. A decomposition of the rate into structural and transport contributions is not intrinsically unique; the constitutive law selects it. Projected configurational power is not additional independent work.

\subsection{Resistance, arrest and thermal influence}
Edelen's nonlinear theory of irreversibility \cite{edelen1972} provides a historical foundation for nonlinear dissipative constitutive relations. In the present convex-potential specialization, write the total internal rate as $\dot q=\dot q_0+\mathcal T_qv$, where $\dot q_0$ is the structural rate and $v$ is the configurational generator. For convex potentials $\mathcal R_0$ and $\mathcal R_v$ minimized at zero, a possible closure is $G\in\partial\mathcal R_0(\dot q_0)$ and $\mathcal T_q^*G\in\partial\mathcal R_v(v)$. The symbol $\partial$ denotes the convex subdifferential in the respective power pairing; the potentials are functions of rates at fixed state and temperature, not stored energies. Under adjoint-compatible boundary conditions the subgradient inequality yields
\[
\langle G,\dot q\rangle=\langle G,\dot q_0\rangle+\langle\mathcal T_q^*G,v\rangle\geq0.
\]
This is a constitutive specialization of the present projection framework, not an attribution of the multilevel projection to Edelen. A convex rate potential, minimized at zero, defines resistance by its subgradient and guarantees nonnegative resistance power. For the reduced local model the potential is
\begin{equation}
 \mathcal R=\tfrac12\eta_d\dot x^2+\tfrac12\eta_s\dot y^2+r_{d0}|x||\dot x|+r_{s0}|y||\dot y|.
\end{equation}
Here the coefficients may depend on temperature, with $\eta_d,\eta_s>0$ and $r_{d0},r_{s0}\geq0$. The dissipative force $G_i$ satisfies $G_i\in\partial_{\dot q_i}\mathcal R$ for $q_i=x,y$. Arrest occurs when the magnitude of the driving force is at most the corresponding threshold. The dissipated power is $\eta_d\dot x^2+\eta_s\dot y^2+r_{d0}|x||\dot x|+r_{s0}|y||\dot y|$, not in general the potential itself. Temperature-dependent resistance may permit thermal recovery, but this requires a specified constitutive law and is not a prediction of the existing isothermal examples.

\subsection{Thermal contributions to configurational forces}
For internal redistribution at fixed temperature field, $f_{\rm conf}=\mathcal T_q^*F$ with $F$ evaluated at the current temperature; its spatial derivatives may contain temperature gradients. If a different material variation also transports temperature according to $\delta_v\Theta=\nabla_X\Theta\cdot v$, the negative free-energy variation contains the additional term $\mathfrak s\nabla_X\Theta\cdot v$. This is a contribution for that specified virtual direction, not a universal extra force to append to the fixed-temperature projection. A complete material symmetry calculation must also transform any other prescribed data and the reference measure as appropriate.

\subsection{Mechanical power and isothermal specialization}
Let $a=(\upsilon_c,\nu_c,J_d,K_d,L_s,N_s)$ denote the six physical rates in the fixed temporal representation. Define the kinetic Legendre energy three-form $\mathcal H_K$ by
\begin{align}
 \mathcal H_K={}&\upsilon_c^i p_i+\tfrac12\nu_c{}^i{}_j j^j{}_i
 +J_d^i\wedge P_i^d+\tfrac12 K_d{}^i{}_j\wedge Q_d{}^j{}_i\notag\\
 &+L_s^i\wedge\Pi_i+\tfrac12 N_s{}^i{}_j\wedge\Xi^j{}_i-\mathcal K.
\end{align}
This includes macroscopic translational and rotational inertia, as well as both internal levels. For a kinetic energy homogeneous of degree two in the joint rates, Euler's identity gives $\mathcal H_K=\mathcal K$, even when the inertia depends on configuration or couples structural levels. For the following balance assume no explicit time dependence of kinetic energy or mechanical background data, no temperature dependence of kinetic energy, and no additional spatial derivatives in kinetic energy. The free energy may depend on temperature. Write $\mathcal H=\mathcal H_K+\Psi$.

Evaluate the first variation on the actual rates, using $u=\upsilon_c$, $\theta=\nu_c$ and $\delta q=\dot q$. The compatible variation identities give $\delta e_c=\dot e_c$, $\delta\omega_c=\dot\omega_c$, $\delta\upsilon_c=\dot\upsilon_c$ and $\delta\nu_c=\dot\nu_c$; the internal variations likewise give the time derivatives. Thus the chain rule and the spatial and temporal boundary terms of Section~\ref{sec:macrobalances} give, on solutions,
\begin{equation}\label{eq:fullpower139c}
 \partial_t\mathcal H=d\big[\beta_\Psi(\dot q)-\beta_c(\upsilon_c,\nu_c)\big]
 +w_b-w_r-\mathfrak s\dot\Theta\,\mu.
\end{equation}
Here $w_b,w_r$ are the bulk applied and resistant power three-forms on the actual rates. In deriving this expression, the temporal boundary coefficient evaluated on the rates is the full momentum--rate pairing, and the bulk action coefficient is resistance minus applied force. Configuration derivatives of kinetic energy are already included in the Euler--Lagrange coefficients; they must not be omitted when inertia depends on geometry. The spatial flux in this sign convention is the negative of the spatial action boundary coefficient. Its boundary integral equals applied boundary power on free traces, with any prescribed-motion reactions included in the external power. If boundary resistance is present, subtract its power as well.

Integrating at uniform prescribed temperature and writing $E=\int_{\mathcal B}\Psi$, $K_{\rm tot}=\int_{\mathcal B}\mathcal H_K$, yields
\begin{equation}
 \frac{d}{dt}(K_{\rm tot}+E)=\mathcal P_{\rm ext}-\mathcal D_{\rm int}.
\end{equation}
For the principal examples only macroscopic applied work is present; internal dissipation need not vanish. The dissipation is counted once, through the actual internal rate paired with its resistance. Under the adjoint-compatible mobility closure above it is the sum of the structural and configurational channel powers, not a third independent source of work.

For varying temperature, with a local dissipative closure and consistent flux, adding the time derivative of $\Theta\mathfrak s\mu$ to (\ref{eq:fullpower139c}) and using the entropy and heat balance gives
\begin{align}
 \frac{d}{dt}\left(K_{\rm tot}+\int_{\mathcal B}u\,\mu\right)
 ={}&\mathcal P_{\rm ext}-\int_{\partial\mathcal B}h\cdot n\,dA
 +\int_{\mathcal B}Q\,\mu .
\end{align}
Dissipation is converted to heat under the stated internal-energy closure, not removed from total energy. If only integrated nonnegativity of mobility power is known, this global mechanical identity does not supply a nonnegative local heat source; the power flux and local entropy production must be specified separately. If kinetic energy depends explicitly on temperature, time or externally controlled background fields, their chain-rule contributions and corresponding supply terms require a separate accounting. The moving-frame representation of this balance is discussed in Appendix~\ref{sec:old13}.

Taking $\Theta=\Theta_0$, $\Psi=W$, and evaluating constitutive coefficients at $\Theta_0$ recovers the mechanical examples. Neglect of inertia additionally gives $G=F$ in the absence of external internal forcing. Transport-only motion is a separate admissibility specialization (Section~\ref{sec:relative}); smooth redistribution can preserve structural content without preserving its spatial configuration, and cannot generate an identically zero transported tensor. The thermal extension is a constitutive framework, not a validated nonisothermal numerical model.

\section{Structural involvement, configurational transitions and mechanical memory}\label{sec:involvement}
\subsection{External mechanical loading and internal structural involvement}
The external loading considered in the principal examples acts through macroscopic forces and moments. No independent external generalized loads are applied to the internal fields. This is a choice of loading conditions, not a restriction on the general virtual-work formulation. Let $m$ denote admissible compatible mechanical coordinates and $z=(z_d,z_s)$ denote internal coordinates, possibly obtained by a finite-dimensional restriction of the geometric fields. At a prescribed uniform temperature, let $E(m,z)$ be the reduced free energy. The external virtual work is $\langle L,\delta m\rangle$, whereas the internal energetic driving force is $-E_{,z}$. Thus, even in the absence of direct external internal loads, changes in $m$ can drive changes in $z$. The reaction $E_{,m}$ in turn depends on the internal state. The extent of internal involvement, rather than the external loading alone, determines the mechanical response.

\subsection{Reciprocal interactions and effective stiffness}
For a smooth energy the mixed derivatives satisfy $E_{,mz}=(E_{,zm})^T$. This is energetic reciprocity; it does not require symmetric kinetic couplings beyond the assumptions of Section~\ref{sec:old14}. On a smooth stationary internal branch $E_{,z}=0$ with positive definite internal Hessian $H=E_{,zz}$, differentiation gives
\begin{equation}
 z_{,m}=-H^{-1}E_{,zm},\qquad K_{\rm rel}=E_{,mm}-E_{,mz}H^{-1}E_{,zm}.
\end{equation}
The second term is positive semidefinite before subtraction. Relaxation of the internal variables therefore reduces the tangent stiffness relative to the frozen-state tangent evaluated at the same state. This is a local equilibrium result, not a general inequality for finite-rate or resisting trajectories. Mechanical stability under load control additionally requires positivity of the appropriate full second variation; internal stability alone is insufficient.

\subsection{Energetic stability and initiation of internal motion}
Stationary energetic stability and initiation of motion are distinct. In a stress-controlled homogeneous specialization, use $e$ for deformation, $P$ for nominal stress, $z=(x,y)$, and let $\chi=e-A_dx^2-A_sy^2$. Write
\begin{equation}
 W=U(\chi)+\Phi(x,y),\qquad P=U'(\chi),\qquad U''>0.
\end{equation}
Elimination of the compatible deformation from $W-Pe$ gives, up to a term depending on $P$ alone,
\begin{equation}
 G_P=\Phi-P(A_dx^2+A_sy^2),\qquad F_i=-G_{P,z_i}.
\end{equation}
The stationary energetic stability test is the second variation of $G_P$. This elimination is justified on the invertible compatible branch and is specific to stress control. For the quartic potential used in Section~\ref{sec:r12}, $A_i$ measures the contribution of the squared internal amplitude to deformation, $k_i$ is its quadratic energy coefficient, $B_i$ its quartic self-energy coefficient and $\kappa$ the mixed quartic coupling coefficient ($i=d,s$). With zero imperfection, the Hessian at the origin is diagonal with entries $k_i-2A_iP$. With positive viscosity $\eta_i$ and resistance $r_{i0}|z_i|$, the actual rate instead satisfies
\begin{equation}
 \eta_i\dot z_i=\operatorname{sgn}(F_i)\max\{ |F_i|-r_{i0}|z_i|,0\}.
\end{equation}
A state can remain arrested even when it is not a strict minimum of $G_P$. In the perfect homogeneous model the exactly zero state remains a solution; a perturbation or an imperfection is required to initiate development. The thresholds below describe ideal sliding branches, not a prediction of instantaneous excitation of an exactly zero state.

\subsection{Successive involvement of internal levels}
For positive amplitudes and negligible imperfection, the ideal forward-sliding branches satisfy
\begin{align}
 B_dx^2-\kappa y^2&=2A_dP-k_d-r_{d0},\\
 B_sy^2-\kappa x^2&=2A_sP-k_s-r_{s0}.
\end{align}
If the mesoscopic mode is the first involved, its onset is $P_d=(k_d+r_{d0})/(2A_d)$ and $x^2=(2A_dP-k_d-r_{d0})/B_d$ on the mesoscopic-only forward branch. The microscopic threshold on that branch is
\begin{equation}
 P_s=\frac{k_s+r_{s0}+\kappa(k_d+r_{d0})/B_d}{2A_s+2\kappa A_d/B_d}.
\end{equation}
This expression requires a positive denominator and an admissible mesoscopic branch at $P_s$. For the representative coefficients in Section~\ref{sec:r12}, $P_d\simeq2.368$ and $P_s\simeq3.635$. These are dimensionless ideal thresholds, not measured finite-rate transition stresses. Positive interlevel coupling promotes microscopic involvement on an already developed mesoscopic branch. Direct macroscopic--microscopic coupling is also present. Neither the sequence of involvement nor the number of transitions is universal: other parameters or loading conditions may produce a different order or simultaneous involvement.

\subsection{Continuous and discontinuous transitions}
The quartic form in squared amplitudes is positive definite if $B_d,B_s>0$ and $B_dB_s>\kappa^2$. On a joint forward-sliding branch the two linear equations for squared amplitudes then have a unique solution, which joins the admissible single-mode branch continuously at its onset. The matrix of coefficients is positive definite, so the active-mode tangent of the ideal forward effective potential is positive definite for strictly positive active amplitudes. This statement is not a stability proof for the full spatial theory. The earlier multiwell specialization in the earlier archival multiwell investigation instead permits metastable branches and discontinuous equilibrium transitions; a finite-viscosity trajectory remains continuous in time. These two constitutive alternatives should not be confused.

\subsection{Configurational resistance, retention and arrest}
Arrest occurs when $|F_i|\le r_{i0}|z_i|$. On an active reverse-sliding branch at zero stress, with positive amplitudes and negligible imperfection,
\begin{align}
 B_dx_r^2-\kappa y_r^2&=r_{d0}-k_d,\\
 B_sy_r^2-\kappa x_r^2&=r_{s0}-k_s.
\end{align}
These are limiting equalities only when both modes remain on reverse-sliding branches down to zero stress; otherwise the arrest inequalities determine admissibility, not a unique residual state. The independent sums $k_i+r_{i0}$ fix the ideal forward relations while the differences $r_{i0}-k_i$ influence reverse motion. Increased resistance can preserve more deformation but suppress reverse motion and thereby reduce the distinction between unloading and reloading. Structural content retention and spatial configurational arrest remain different concepts in the general geometric theory.

\subsection{Residual deformation and mechanical memory}
With $U'(0)=0$ and an invertible compatible response $\chi(P)$, the residual deformation at zero stress is $e_r=A_dx_r^2+A_sy_r^2$. At any common stress the difference between two histories is
\begin{equation}
 e^{(2)}-e^{(1)}=A_d[(x^{(2)})^2-(x^{(1)})^2]+A_s[(y^{(2)})^2-(y^{(1)})^2].
\end{equation}
The compatible contribution cancels exactly. This identifies the two internal contributions to the observed deformation gap, without attributing the entire gap to whichever mode was last excited. Different internal histories can also have the same macroscopic deformation because this weighted sum is not an injective map of the two amplitudes. The dissipation depends on the individual rates and resistances; identical deformation does not establish identical internal dissipation. The representative isothermal cycles in Section~\ref{sec:r12} illustrate these consequences. These reduced amplitudes are constitutive coordinates, not a direct identification of spatial defect densities or a demonstration of topological change.

\section{Mechanical examples: structural involvement and configurational evolution}\label{sec:r12}
This section combines exact periodic relative-redistribution diagnostics, reduced evolution and stability models, and a spatial shear calculation. For the complementary stress-controlled amplitude model, the two internal amplitudes are reduced constitutive coordinates, not an unrestricted spatial solution of the full geometric theory. Essential variational derivations are retained in the appendices. The supplementary material (independently numbered) provides amplitude sensitivity and energy diagnostics (Section 1), finite-rate and thermal investigations (Section 2), reproducibility details (Section 3), and localized variational derivations (Section 4). Full numerical histories and scripts are supplied separately in the computational archive. The principal text retains the results needed to assess the mechanical mechanisms. In dimensionless variables let $q=e-A_dx^2-A_sy^2$, $W=U(q)+\Phi(x,y)$ and $P=U'(q)$. We use
\begin{equation}
\Phi=\tfrac12(k_dx^2+k_sy^2)+\tfrac14(B_dx^4+B_sy^4)-\tfrac12\kappa x^2y^2-\delta(x+y).
\end{equation}
The representative parameters are $A_d=0.19$, $A_s=0.12$, $B_d=0.35$, $B_s=0.20$, $\kappa=0.02$, $\delta=10^{-4}$, $k_d=0.28$, $k_s=0.24$, $r_{d0}=0.62$, $r_{s0}=0.66$. Both viscosities equal unity. The compatible deformation is a fixed monotone piecewise cubic Hermite interpolation of the tabulated compliance relation in the supplement. The stress scale maps the reaction in Ref.~\cite{p3} at deformation 3.4 to $P=4$. The four peak stresses correspond to parent deformations $0.8,2,3.1,3.4$. The stress rate has magnitude $0.002$, with zero-stress holds of duration 30 and no resetting between cycles.
\subsection{Geometric interpretation and variational reduction}
Let $\mathcal Q(e,x,y)$ be a smooth admissible family of continuum configurations, with fixed reference volume normalized to unity. Its macroscopic coordinate is the imposed deformation $e$ and its internal coordinates parameterize two selected geometric modes. Restricting the stored-energy functional to this family gives $W(e,x,y)$. At fixed $e$, and for internal variations with zero energetic boundary work, the reduced driving covectors are
\begin{equation}
 F_i=-\partial_{z_i}W=\langle F,\partial_{z_i}\mathcal Q\rangle,
 \qquad (z_d,z_s)=(x,y),
\end{equation}
where $F$ is the bulk energetic covector and the brackets denote its integrated pairing with the mode tangent. If the boundary work does not vanish, the right side must additionally contain $-\int_{\partial\mathcal B}\beta_W(\partial_{z_i}\mathcal Q)$. This is the chain rule for the restricted functional; it is not an additional force postulate. If a mode tangent is of the restricted transport form $\partial_{z_i}\mathcal Q=\mathcal T_{\mathcal Q}v_i$, its generalized force is the corresponding configurational force paired with $v_i$, including boundary power. Otherwise the mode represents more general structural evolution. No identification of all internal amplitude changes with pure material transport is required.

For example, in a unit Cartesian reference cube with coordinates $(X,Y,Z)$, an admissible illustrative family is $e_d^1=dX$, $e_d^2=dY$, $e_d^3=(1+x f(X,Y))dZ$, $\omega_d=0$, $T_s=0$, $\Omega_s{}^1{}_3=y g(X,Y)dX\wedge dY$ with its skew partner. Here $f,g$ are fixed smooth mode shapes and $1+xf>0$. Then
\begin{align}
 T_d^3&=x\,df\wedge dZ, &\Omega_d&=0,\\
 S^1&=-yg(1+xf)dX\wedge dY\wedge dZ, &R&=0.
\end{align}
Thus $x$ and $y$ can measure amplitudes of different internal geometric fields, and the derived microscopic characteristic can depend on both. This family is illustrative, not the spatial solution underlying the fitted quartic coefficients. In particular, the zero-amplitude state need not lie on the same orbit of invertible material transformations as a nonzero incompatibility field. A transport-only evolution cannot generate a nonzero field by pullback of a zero field. Structural excitation and redistribution may both contribute to a reduced coordinate; the present scalar model does not distinguish their shares or establish defect creation or topological change.

The constitutive ansatz $W=U(e-A_dx^2-A_sy^2)+\Phi(x,y)$ assumes an additive internal contribution to deformation, even in the sign of each mode in the perfect model. It is a phenomenological choice, not a universal consequence of the geometric definitions. Its reciprocal coupling follows by differentiation: $P=W_{,e}=U'(q)$ and $F_i=2A_iPz_i-\Phi_{,z_i}$. In a quasistatic stress-controlled experiment the restricted potential is $W-Pe$; eliminating $e$ gives the internal potential $G_P$ of Section~\ref{sec:involvement}. With no directly applied internal loads and negligible internal inertia, the reduced variational resistance law is $F_i\in\partial_{\dot z_i}\mathcal R$. Hence the reduced energy inequality is a direct consequence of restricted power and a convex rate potential. The coefficients and mode shapes would have to be obtained from a specified continuum energy, boundary-value problem and dissipation law to establish a quantitative continuum reduction.

\subsection{An exact relative-redistribution diagnostic}\label{sec:relativephase}
Consider the periodic reference cell $0\leq X<2\pi$, $0\leq Y\leq 1$, $0\leq Z\leq 1$, with Euclidean reference volume and norm, in a fixed compatible parallel frame. Let $0<a,b<1$, and prescribe the internal configurations
\begin{align}
 e_d^3&=m(X)\dd Z, &m(X)&=1+a\cos X,\\
 e_d^1&=\dd X,\quad e_d^2=\dd Y, &\omega_d&=0,\\
 T_s&=0, &\Omega_s{}^1{}_3&=n_\theta(X)\dd X\wedge\dd Y,\\
 n_\theta(X)&=1+b\cos(X+\theta),&\Omega_s{}^3{}_1&=-\Omega_s{}^1{}_3 .
\end{align}
All other independent curvature components vanish. The mesoscopic coframe is nondegenerate. The phase $\theta$ is a relative microscopic pullback generated by the periodic translation $\partial_X$ (Appendix~\ref{sec:relative}), with mesoscopic geometry fixed. Consequently, the separate microscopic flux $\int n_\theta\dd X$, its squared norm integral, and indeed all integrals of functions of $n_\theta$ are invariant under this motion. All mesoscopic fields remain fixed. The derived mixed characteristic, however, is
\begin{equation}
 S^1=-m n_\theta\dd X\wedge\dd Y\wedge\dd Z,\qquad R=0.
\end{equation}
The squared norm $|S|^2=m^2n_\theta^2$ uses the fixed reference metric. This mixed characteristic is not itself transported by the microscopic pullback alone.

For a scalar axial displacement $u$, consider the particular reduced continuum energy per reference volume
\begin{equation}
 W=\tfrac12(C_0+\gamma |S|^2)(\partial_Z u)^2
 +\tfrac12\mu[(\partial_Xu)^2+(\partial_Yu)^2]+W_{\rm sep},
\end{equation}
where $C_0,\gamma,\mu>0$ and the integral of $W_{\rm sep}$ consists of separate mesoscopic and microscopic contributions invariant under the indicated phase shift and independent of $u$. This is an assumed constitutive specialization, not a derived universal modulus. Prescribe $u=0$ and $u=\varepsilon$ on the two axial ends, periodicity in $X$, and zero lateral scalar traction in $Y$. For each frozen phase, $u=\varepsilon Z$ satisfies the scalar Euler equation and boundary data and uniquely minimizes the strictly convex displacement energy. The mean axial reaction is therefore
\begin{align}
 \overline P(\varepsilon,\theta)&=\varepsilon[C_0+\gamma I(\theta)],\\
 I(\theta)&=\frac{1}{2\pi}\int_0^{2\pi}m^2n_\theta^2\,\dd X\notag\\
 &=(1+a^2/2)(1+b^2/2)+2ab\cos\theta
 +\frac{a^2b^2}{8}\cos(2\theta).
\end{align}
In particular,
\begin{equation}
 \overline P(\varepsilon,0)-\overline P(\varepsilon,\pi)=4\gamma ab\varepsilon.
\end{equation}
The result is exact for this scalar mechanical specialization. For $a=b=1/2$, $C_0=\gamma=1$ and $\varepsilon=1$, the two mean reactions are $2.7734375$ and $1.7734375$, respectively, despite identical individual content measures. The use of periodic transport avoids boundary exchange of microscopic content. This does not assert conservation of arbitrary defect measures under general non-volume-preserving transport.

At fixed imposed displacement the generalized configurational force per cell volume is
\begin{equation}
 F_\theta=-\tfrac12\gamma\varepsilon^2 I'(\theta)
 =\gamma\varepsilon^2\left(ab\sin\theta+\frac{a^2b^2}{8}\sin2\theta\right).
\end{equation}
It is the restriction of the energetic covector to the relative translation direction, not an additional supply of work. A mobility law $\dot\theta=M F_\theta$, $M\geq0$, yields nonnegative dissipation $M F_\theta^2$ and preserves the separate primary-field content measures. At nonzero imposed displacement, the aligned state $\theta=0$ is unstable and the opposed state $\theta=\pi$ is stable within this one-phase gradient evolution when $M>0$; the exactly aligned state nevertheless remains stationary without a perturbation. The calculation concerns a prescribed mesoscopic state and a restricted microscopic mode, not unrestricted full-field stability. It establishes a mechanical consequence of relative organization at fixed content and supplies an analytical benchmark for later controlled evolution comparisons. It does not establish that the same effect is absent from other spatially resolved constitutive theories.

\subsection{A continuum realization of the cooperative amplitude energy}\label{sec:cooperativeenergy}
The mixed characteristic $S$ provides one geometric coupling, but its positive quadratic energy alone does not explain the negative mixed quartic coefficient in the representative amplitude model. We therefore give a separate, explicit constitutive realization of that model. This is a restricted scalar specialization with a fixed Euclidean reference metric, not a derivation of material constants from experiments.

Use the periodic cell of Section~\ref{sec:relativephase}, a positive integer $N$, and the fields
\begin{align}
 e_d^1&=\dd X,\qquad e_d^2=\dd Y+(x/N)\cos(NX)\dd Z,\notag\\
 e_d^3&=(1+(x/N)\sin(NX))\dd Z,\qquad \omega_d=0,\notag\\
 T_s&=0,\qquad \Omega_s{}^1{}_3=y\dd X\wedge\dd Y,
 \quad \Omega_s{}^3{}_1=-\Omega_s{}^1{}_3 .
\end{align}
The other microscopic components vanish. The coframe is nondegenerate for $|x|<N$. Its torsion components are $T_d^2=-x\sin(NX)\dd X\wedge\dd Z$ and $T_d^3=x\cos(NX)\dd X\wedge\dd Z$. Define the reference-metric invariants
\begin{equation}
 A=\sum_i |T_d^i|^2,\qquad B=\tfrac12\sum_{i,j}|\Omega_s{}^i{}_j|^2 .
\end{equation}
The norm of each elementary orthonormal exterior product is one. Thus $A=x^2$, $B=y^2$ pointwise, $R=0$, and $S^1=-y(1+(x/N)\sin(NX))\dd X\wedge\dd Y\wedge\dd Z$. With cell averages denoted by brackets,
\begin{equation}
 \langle |S|^2\rangle=y^2\left(1+\frac{x^2}{2N^2}\right).
\end{equation}

Let $e$ be the scalar compatible axial deformation in the prescribed parallel frame. Choose the local stored energy density
\begin{align}
 w={}&U(e-A_d A-A_s B)+\tfrac12 k_d A+\tfrac12 k_s^0 B\notag\\
 &+\tfrac14 b_d A^2+\tfrac14 b_s B^2
 +\tfrac{\lambda}{2}(A-B)^2+\tfrac{\gamma_S}{2}|S|^2 .
 \label{eq:cooperativecontinuum}
\end{align}
Here $b_d,b_s,k_d,k_s^0>0$ and $\lambda,\gamma_S\geq0$. The mismatch penalty is a constitutive preference for correlated normalized intensities, not a geometric identity. The two intensities are dimensionless (or scaled by prescribed characteristic intensities before taking their difference). The positive mixed-characteristic energy competes with this preference. For the prescribed homogeneous compatible deformation and the above modes, the cell average is exactly
\begin{align}
 \langle w\rangle={}&U(e-A_dx^2-A_sy^2)
 +\tfrac12[k_dx^2+(k_s^0+\gamma_S)y^2]\notag\\
 &+\tfrac14[(b_d+2\lambda)x^4+(b_s+2\lambda)y^4]\notag\\
 &+\left(-\lambda+\frac{\gamma_S}{4N^2}\right)x^2y^2 .
\end{align}
Consequently the perfect amplitude energy used in this section is recovered with
\begin{align}
 k_s&=k_s^0+\gamma_S, & B_i&=b_i+2\lambda,\notag\\
 \kappa&=2\lambda-\frac{\gamma_S}{2N^2} .
\end{align}
A cooperative coupling ($\kappa>0$) requires $\lambda>\gamma_S/(4N^2)$; a positive $|S|^2$ term by itself instead gives a competitive contribution. The perfect representative coefficients are obtained, for example, with $N=4$, $\gamma_S=0.1$, $\lambda=0.0115625$, $k_s^0=0.14$, $b_d=0.326875$, and $b_s=0.176875$. All these coefficients are positive. The quartic determinant $B_dB_s-\kappa^2=0.0696>0$ agrees with the earlier coercivity condition. The small imperfection $-\delta(x+y)$ in the numerical model remains an explicit symmetry-breaking seed; it is not generated by the invariant density above. It could be represented by linear pairings with prescribed normalized material mode templates, but is unnecessary for this perfect-energy realization.

The restricted macroscopic reaction and internal driving forces therefore coincide with the perfect reduced model: $P=U'(e-A_dx^2-A_sy^2)$ and
\begin{align}
 F_x&=(2A_dP-k_d)x-B_dx^3+\kappa xy^2,\\
 F_y&=(2A_sP-k_s)y-B_sy^3+\kappa x^2y .
\end{align}
The derivation is exact on the chosen admissible family, for $|x|<N$. It establishes a constitutive possibility for the earlier cooperative model without claiming that the mismatch penalty is uniquely implied by geometry. It does not establish full-field equilibrium of the internal modes, nor that their amplitude changes are pullbacks. In particular, this family is distinct from the relative-phase family of Section~\ref{sec:relativephase}: pure translation preserves the amplitude of a constant microscopic curvature, whereas a change of $y$ need not preserve it. A combined amplitude-and-phase family and separate mobilities are needed for a controlled comparison of structural excitation and redistribution. The earlier numerical histories are retained, not recomputed; the new realization justifies the perfect stored energy within a restricted continuum ansatz, not the fitted compliance or resistance coefficients independently.

\subsection{Controlled separation of structural evolution and redistribution}\label{sec:controlled13104}
To isolate the two evolution channels, extend the periodic family of Section~\ref{sec:relativephase} by allowing both amplitudes $a,b$ to vary in time as well as the phase $\theta$. The amplitudes describe mesoscopic torsion and microscopic curvature fluctuations, respectively, while the phase is the relative microscopic translation. The separate mean squared torsion is $a^2/2$, and the mean squared microscopic curvature (with the normalized skew pairing) is $1+b^2/2$. Thus a phase change alone preserves both measures, while amplitude changes generally do not. The amplitude variations are selected structural modes, not assumed to be generated by material translations. Only the microscopic field is translated in the phase channel; this is the relative-motion specialization of Appendix~\ref{sec:relative}.

Use the same scalar equilibrium $u=\varepsilon Z$ and mean energy in all four calculations:
\begin{align}
 E(\varepsilon,a,b,\theta)&=\tfrac12\varepsilon^2[1+I(a,b,\theta)]
 +\tfrac{k}{2}[(a^2-a_0^2)^2+(b^2-b_0^2)^2],\\
 I(a,b,\theta)&=(1+a^2/2)(1+b^2/2)+2ab\cos\theta
 +\tfrac18 a^2b^2\cos(2\theta).
\end{align}
Here $k>0$ is a structural energy coefficient and $a_0,b_0$ are preferred amplitudes. The added nonnegative cell-averaged energy is a constitutive choice in the separate invariant measures, not a unique local constitutive law. It has zero first derivative at the initial amplitudes. The mean mechanical reaction is $P=E_{,\varepsilon}=\varepsilon(1+I)$. All quantities are dimensionless. Define the generalized driving forces $F_a=-E_{,a}$, $F_b=-E_{,b}$ and $F_\theta=-E_{,\theta}$. Explicitly,
\begin{align}
 F_a&=-\tfrac12\varepsilon^2[a(1+b^2/2)+2b\cos\theta
 +ab^2\cos(2\theta)/4]-2ka(a^2-a_0^2),\\
 F_b&=-\tfrac12\varepsilon^2[b(1+a^2/2)+2a\cos\theta
 +a^2b\cos(2\theta)/4]-2kb(b^2-b_0^2),\\
 F_\theta&=\varepsilon^2[ab\sin\theta+a^2b^2\sin(2\theta)/8].
\end{align}
The restricted mobility law is
\begin{equation}
 \dot a=sM F_a,\qquad \dot b=sM F_b,\qquad
 \dot\theta=rM_\theta F_\theta,
\end{equation}
where $M,M_\theta>0$ are modal mobilities and $s,r\in\{0,1\}$ activate structural evolution and relative redistribution, respectively. The four cases are frozen $(0,0)$, structural $(1,0)$, redistribution $(0,1)$ and combined $(1,1)$. These are restricted constitutive channels, not a unique orthogonal splitting of the full continuum tangent space. The chain rule gives the exact energy identity
\begin{equation}
 \dot E=P\dot\varepsilon-sM(F_a^2+F_b^2)-rM_\theta F_\theta^2.
\end{equation}
Both dissipation contributions are nonnegative, and the only external power is mechanical. The phase may remain changed when $\varepsilon=0$ because its driving force vanishes there. This is configurational memory, not a prediction of residual axial strain under zero stress in this particular energy.

For the controlled test take $a_0=b_0=0.5$, $\theta(0)=\pi/3$, $k=4$, $M=M_\theta=1$. All cases start at the same state, with $\varepsilon=0$. Prescribe piecewise linear deformation through time--deformation pairs $(0,0),(10,1),(20,0),(25,0),(37,1.2),(49,0),(54,0)$. The initial nonzero phase avoids the exactly aligned stationary solution. The amplitude symmetry is preserved by the equations in this test; the computation is not a test of asymmetric perturbations. Integrate each smooth loading interval with the adaptive Dormand--Prince method (RK45), relative tolerance $10^{-10}$, absolute tolerance $10^{-12}$, maximum step $0.1$, and output spacing $0.02$. Repeat with maximum step $0.05$. Integrate the work and both dissipations as additional scalar evolution equations. The largest absolute discrepancy in the work--energy balance is $1.9\times10^{-11}$ to two significant figures (less than $2\times10^{-11}$); the maximum difference of any recorded state or diagnostic between these two step caps is less than $5\times10^{-11}$. These checks assess the modal time integration, not spatial convergence or an independent quadrature. All recorded amplitudes lie between $0.2835$ and $0.5612$, so the coframe remains nondegenerate along the computed paths.

\begin{table}[htbp]\centering\small
\begin{tabular}{lrrrr}
\hline
Case & $P(10)$ & $P(37)$ & $\theta(25)$ & $\theta(54)$\\
\hline
Frozen &2.51172&3.01406&1.04720&1.04720\\
Structural &2.26836&2.60581&1.04720&1.04720\\
Redistribution &2.11790&2.13645&2.49490&3.09687\\
Combined &2.14927&2.07837&2.36618&3.10452\\
\hline
\end{tabular}
\caption{Matched deformation histories: reactions at the prescribed loading maxima and phases before reloading and at the final time (radians). These are reactions at prescribed maxima, not necessarily maximum reactions.}\label{tab:controlled13104}
\end{table}
\begin{figure}[htbp]\centering\includegraphics[width=.82\textwidth]{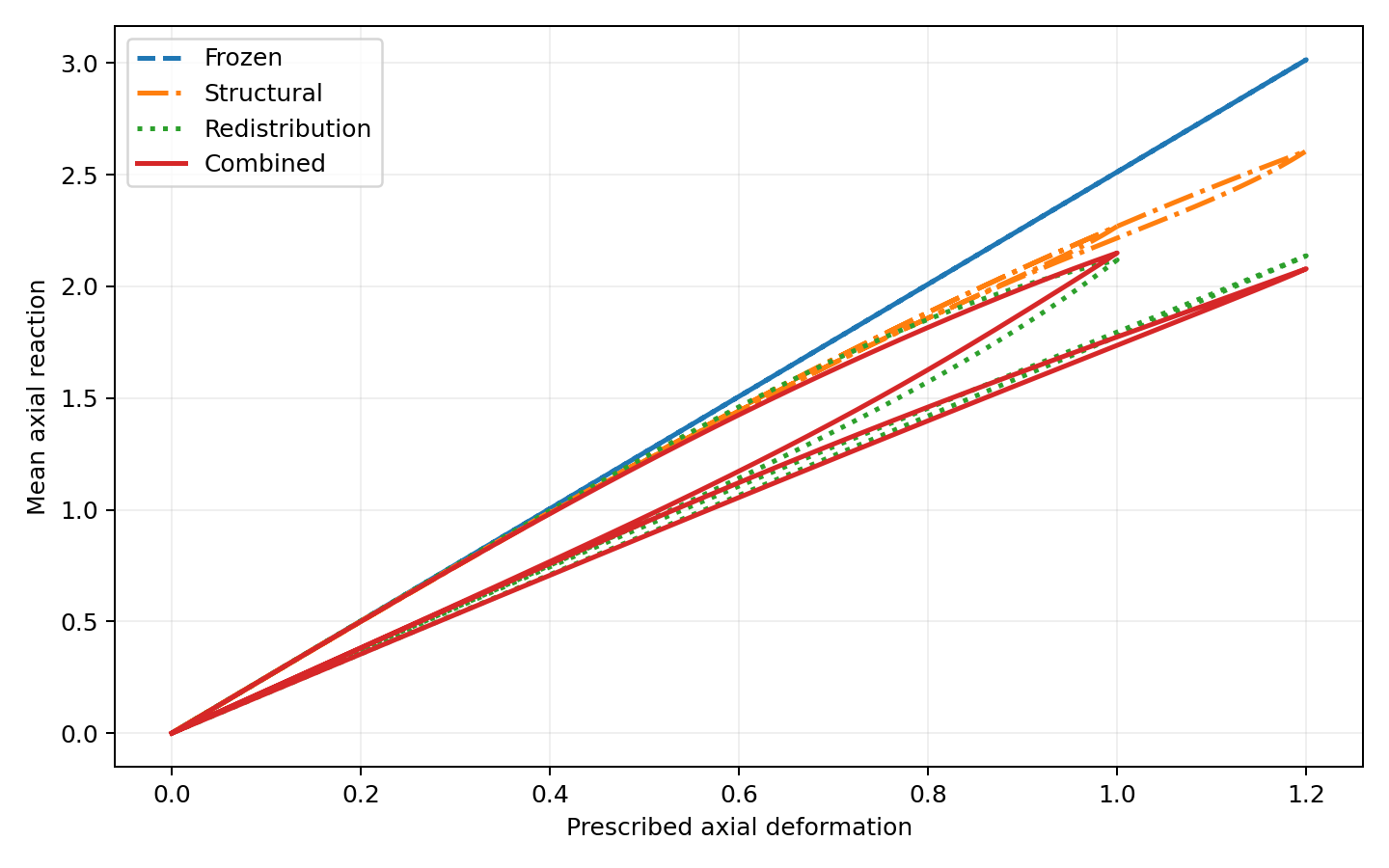}\caption{Identical prescribed loading, unloading and reloading histories under four internal mobility choices. The pure redistribution case changes the mechanical reaction without changing the separate primary-field content measures.}\label{fig:controlledreaction}\end{figure}
\begin{figure}[htbp]\centering\includegraphics[width=.75\textwidth]{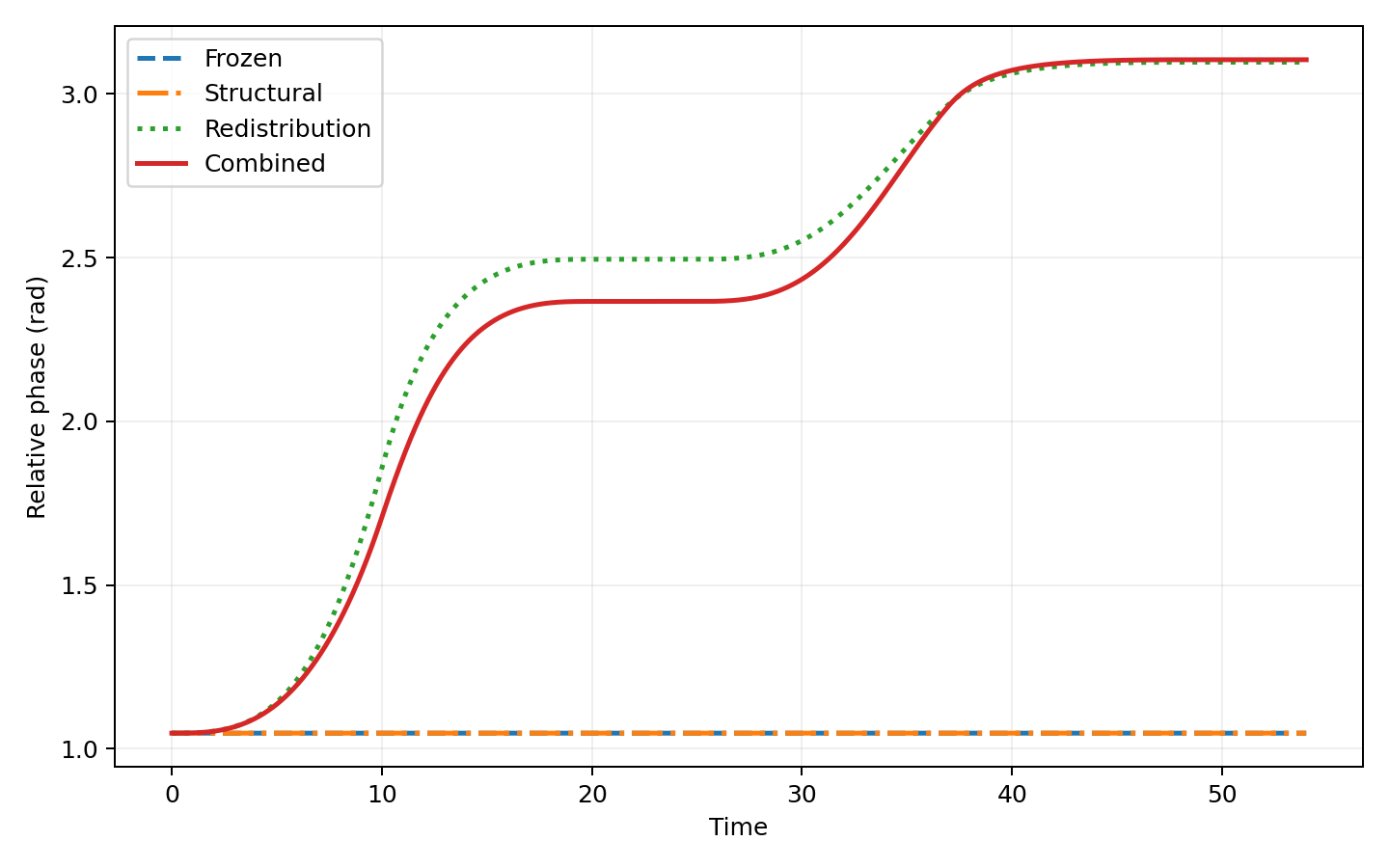}\caption{Relative microscopic phase during both loading cycles. During zero-deformation holds the phase is retained without a phase resistance law.}\label{fig:controlledphase}\end{figure}
\begin{figure}[htbp]\centering\includegraphics[width=.75\textwidth]{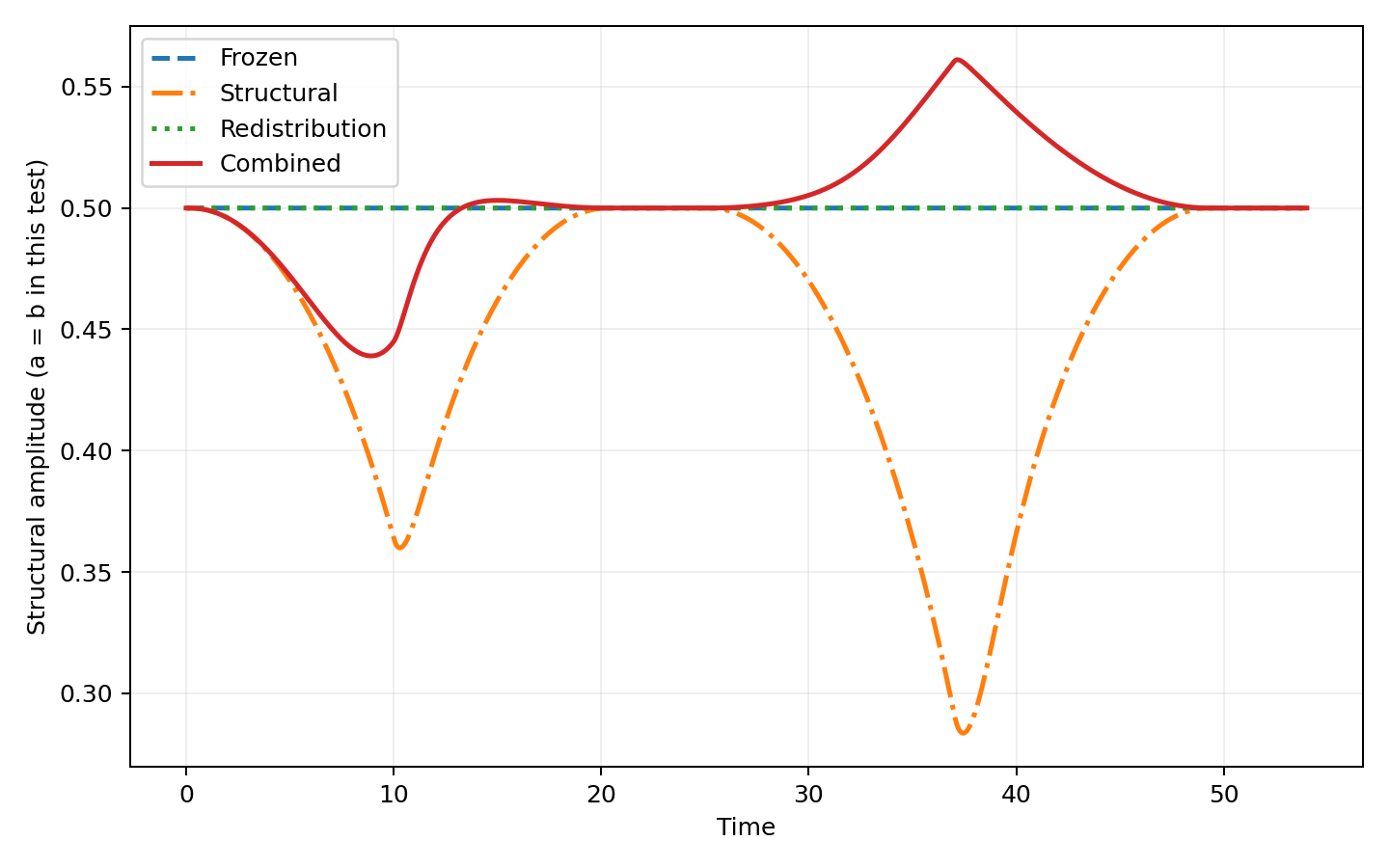}\caption{Structural amplitudes (equal here by symmetry). The combined case can increase amplitudes above their initial values after sufficient relative redistribution.}\label{fig:controlledamplitude}\end{figure}
\begin{table}[htbp]\centering\small
\begin{tabular}{lrrr}\hline
Case & Structural dissipation & Redistribution dissipation & Work\\\hline
Frozen &0&0&0\\
Structural &0.033329&0&0.033329\\
Redistribution &0&0.234173&0.234173\\
Combined &0.005189&0.205949&0.211138\\\hline
\end{tabular}
\caption{Cumulative normalized work and dissipations at the end of the two cycles and zero-deformation hold. Final stored energies are negligible at the displayed precision.}\label{tab:controlleddissipation}
\end{table}

Table~\ref{tab:controlled13104} and Figs.~\ref{fig:controlledreaction}--\ref{fig:controlledamplitude} demonstrate that the redistribution-only reaction at the first prescribed loading maximum is about $15.68$ percent below the frozen reaction, and at the second it is about $29.12$ percent below the frozen reaction, although the individual structural content measures are exactly unchanged. The combined response is not a linear superposition of the two separate responses: redistribution changes the amplitude forces, and amplitude evolution changes the phase force. Table~\ref{tab:controlleddissipation} displays the corresponding differences in dissipation. The phase retained before the second loading changes the mechanical response even when the amplitudes are fixed. In this model the structural-only amplitudes recover to their preferred values during the final hold to numerical precision; the phase-only case retains a changed organization. This comparison supplies a controlled demonstration of the distinct mechanical role of relative geometric redistribution, without claiming that the effect cannot be represented by another spatially resolved constitutive theory. The parameters are illustrative and uncalibrated, and the results are restricted to the prescribed periodic modes, scalar equilibrium and viscous mobility. No full-field or experimental validation follows from this test. The separate computational archive contains the integration code and numerical histories; supplementary Section 3 describes the archive.

\subsection{Configurationally induced loss of macroscopic tangent stability}\label{sec:phaseinstability}
The preceding matched-history experiment distinguishes reduced mechanical reactions from instability. Reanalysis of its saved redistribution-only histories gives minimum consecutive-sample reaction slopes of $1.0104$ and $1.6955$ on the first and second increasing-deformation intervals, respectively. The corresponding combined-evolution minima are $1.4736$ and $1.5209$. Thus these sampled loading paths do not themselves demonstrate negative tangent stiffness. Moreover, with fixed amplitudes and no phase-restoring energy, the equilibrated phase is opposed ($\theta=\pi$) for every positive deformation, and its relaxed tangent is positive. To investigate actual equilibrium instability, introduce a separate constitutive specialization with a relative-organization energy.

Keep the periodic geometry of Section~\ref{sec:relativephase} and fix both amplitudes at $a=b=1/2$. Write $p=ab$, $d_2=a^2b^2/8$ and $C=1+(1+a^2/2)(1+b^2/2)$; these dimensionless constants specify the cell stiffness. The positive frozen stiffness and total cell energy are
\begin{align}
 K(\theta)&=C+2p\cos\theta+d_2\cos(2\theta),\\
 E(\varepsilon,\theta)&=\tfrac12\varepsilon^2K(\theta)+h(1-\cos\theta),\qquad h>0.
\end{align}
Here $h$ is a constitutive preference for aligned internal organization in the unloaded cell, not a direct external force. It has a nonnegative continuum realization: the normalized cell average of $\eta[(m-1)-(n_\theta-1)]^2/2$ equals $\eta(a^2+b^2)/4-\eta ab\cos\theta/2$. For the chosen equal amplitudes, $h=\eta ab/2$ gives precisely the added phase energy. Both separate structural contents remain unchanged. The preference energy is additional to the constitutive law of the preceding example; it is not inferred from those numerical histories.

\begin{figure}[htbp]\centering\includegraphics[width=.82\textwidth]{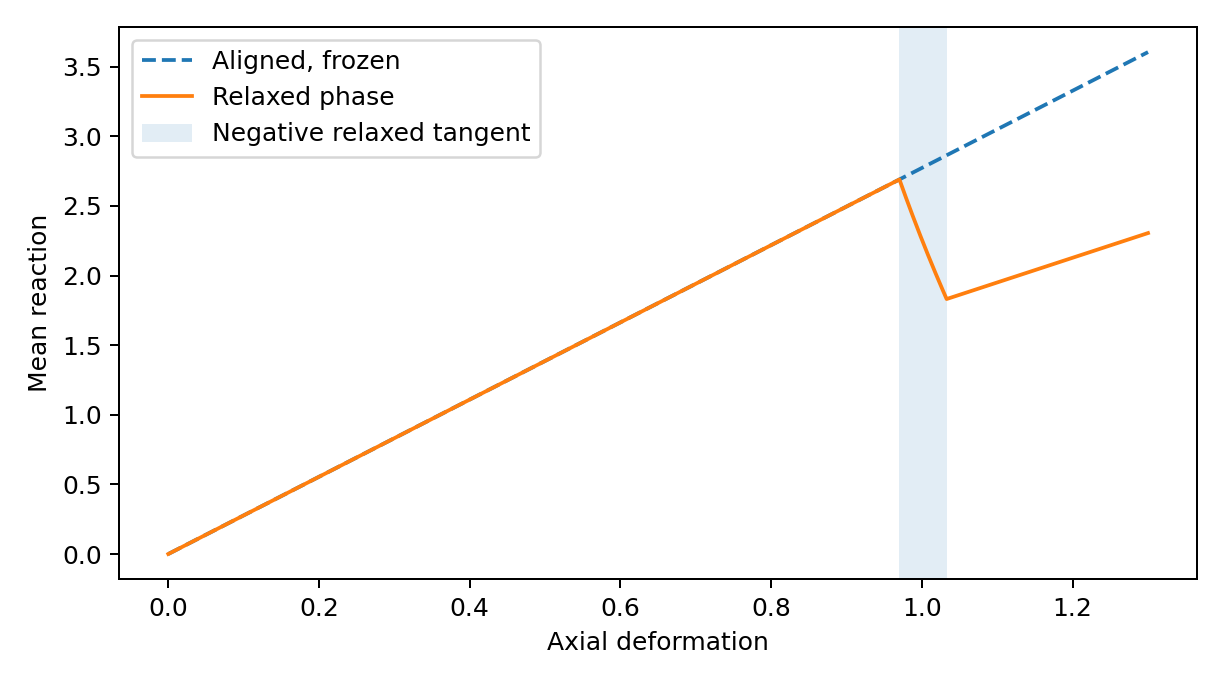}\caption{Exact phase-relaxed reaction with an additional alignment energy, compared with frozen aligned geometry. The shaded interval is stable with respect to phase variations at prescribed deformation but has negative relaxed mechanical tangent.}\label{fig:phaseinstability}\end{figure}

The phase driving force and reaction are
\begin{equation}
 F_\theta=\sin\theta[\varepsilon^2(p+2d_2\cos\theta)-h],\qquad P=\varepsilon K(\theta).
\end{equation}
With positive phase mobility $M_\theta$, the evolution $\dot\theta=M_\theta F_\theta$ satisfies $\dot E=P\dot\varepsilon-M_\theta F_\theta^2$. For the equilibrium calculation take $\varepsilon\geq0$ and $p>2d_2>0$. Minimizing the energy over the phase is equivalent to minimizing a convex quadratic in $c=\cos\theta\in[-1,1]$ for $\varepsilon>0$. The aligned phase is minimizing up to $\varepsilon_-=(h/(p+2d_2))^{1/2}$, and the opposed phase is minimizing after $\varepsilon_+=(h/(p-2d_2))^{1/2}$. Between these thresholds the minimizing phase satisfies
\begin{equation}
 c=\frac{h/\varepsilon^2-p}{2d_2},\qquad \theta=\arccos c
\end{equation}
(up to the equivalent sign of the phase). Its phase Hessian (the second derivative at fixed deformation) is $H=E_{,\theta\theta}=2d_2\varepsilon^2\sin^2\theta>0$ in the open interval. At either threshold it vanishes, so the usual Schur complement is applied only on the open smooth branch. Differentiating the equilibrium equation yields
\begin{equation}
 K_{\rm rel}=\frac{\dd P}{\dd\varepsilon}=K-\frac{(\varepsilon K_{,\theta})^2}{H}
 =K-\frac{2(p+2d_2c)^2}{d_2}.
\end{equation}
The second term is a relaxation correction, not a negative frozen elastic modulus. At $h=p=1/4$, $d_2=1/128$, one has $\varepsilon_-=\sqrt{16/17}\simeq0.97014$ and $\varepsilon_+=\sqrt{16/15}\simeq1.03280$. At $\varepsilon=1$, $c=0$, $H=1/64$, $K=2.2578125$, and $K_{\rm rel}=-13.7421875$. In fact the relaxed slope is negative throughout the intermediate open interval: substituting $c\in(-1,1)$ gives $K_{\rm rel}=C-d_2-2p^2/d_2-6pc-6d_2c^2<0$. The frozen tangent is positive for all phases, with minimum $1.7734375$. Figure~\ref{fig:phaseinstability} shows the exact equilibrium reaction.
Under a prescribed dead load $P_{\rm ext}$ the potential is $E-P_{\rm ext}\varepsilon$. At an equilibrium on the intermediate branch the Hessian in $(\varepsilon,\theta)$ has determinant $H K_{\rm rel}<0$, hence a negative eigenvalue: the equilibrium is unstable to coupled variations even though each diagonal stiffness is positive. Under prescribed deformation the same phase equilibrium is locally stable. This is an equilibrium instability of the restricted two-coordinate model, not a proof of continuum localization or loss of ellipticity. A finite loading-device stiffness $k_L$ adds $k_L$ to the relaxed tangent, so local stability in this model requires $k_L+K_{\rm rel}>0$ when $H>0$. A negative slope in a transient rate-dependent history alone would not establish this equilibrium criterion. The example establishes a sufficient constitutive mechanism for macroscopic instability at retained individual structural content; no experimental calibration or unrestricted continuum stability is claimed.

\subsection{Independent resistance, arrest and mechanical memory}\label{sec:fixedresistance}
The alignment-energy model of Section~\ref{sec:phaseinstability} distinguishes energetic recovery from configurational arrest. Introduce a positive phase viscosity $\eta_\theta$ and nonnegative dry resistance $r_\theta$, held independent of the stored-energy parameters. The evolution inclusion and its equivalent scalar equation are
\begin{align}
 \eta_\theta\dot\theta+r_\theta\operatorname{Sign}(\dot\theta)&\ni F_\theta,\\
 \dot\theta&=\eta_\theta^{-1}\operatorname{sign}(F_\theta)(|F_\theta|-r_\theta)_+.
\end{align}
Here $\operatorname{Sign}$ denotes the set-valued sign graph, equal to $[-1,1]$ at zero, and $(s)_+=\max(s,0)$. Multiplication by the rate gives $\dot E=P\dot\varepsilon-\mathcal D_\theta$, with $\mathcal D_\theta=\eta_\theta\dot\theta^2+r_\theta|\dot\theta|\geq0$. At zero deformation, arrest is admissible exactly when $h|\sin\theta|\leq r_\theta$. For $0<r_\theta<h$ and $0\leq\theta\leq\pi$, the arrest intervals are $[0,\arcsin(r_\theta/h)]$ and $[\pi-\arcsin(r_\theta/h),\pi]$. They describe admissible arrested states, not the set reached by a given history. At zero resistance the opposed state is an unstable equilibrium of the unloaded energy, not a stable energy minimum.

\begin{figure}[htbp]\centering\includegraphics[width=.82\textwidth]{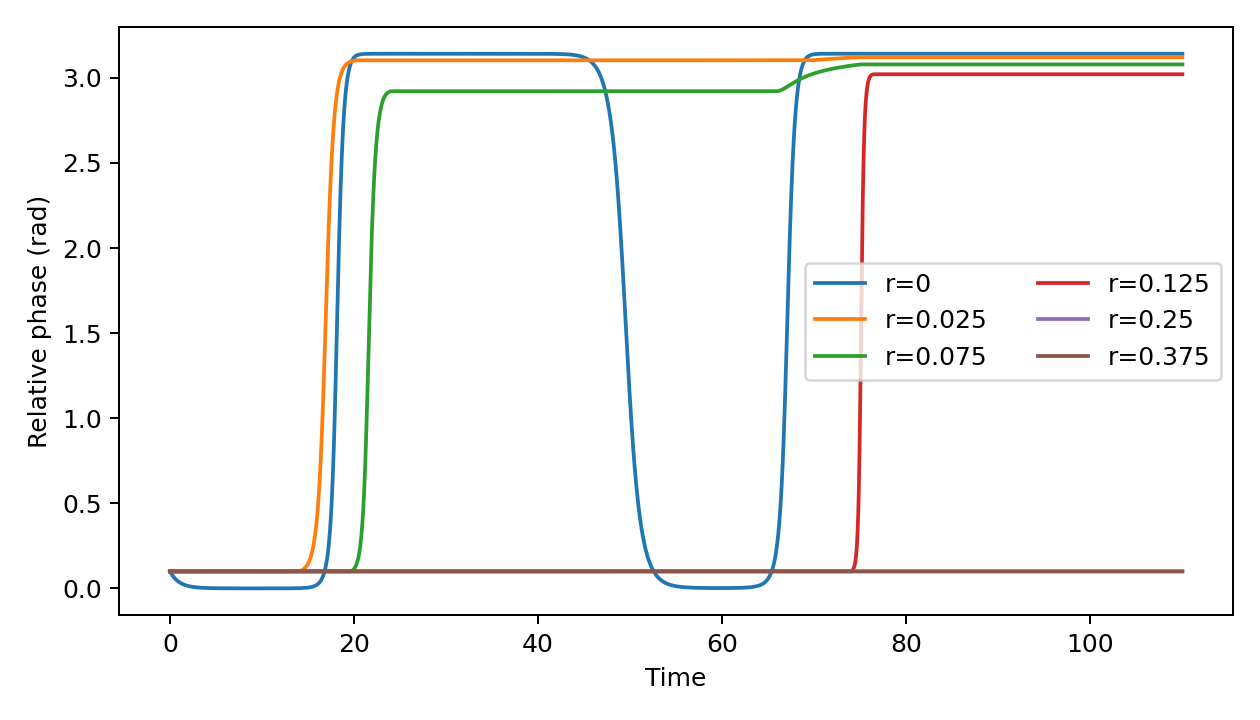}\caption{Relative phase during identical two-cycle deformation histories with independent dry resistance. The stored energy and individual structural contents are unchanged across cases.}\label{fig:phasefixed}\end{figure}

For a matched numerical comparison retain $a=b=1/2$, $p=h=1/4$, $d_2=1/128$ and $C=2.265625$. Choose $\eta_\theta=0.25$ and a common small initial phase $\theta_0=0.1$ rad; an exactly aligned state would have zero driving force even beyond its loss of stability. This seed is initially out of equilibrium for zero resistance. The piecewise linear prescribed deformation has time knots $(0,20,40,50,75,100,110)$ and values $(0,2,0,0,2.5,0,0)$, so both ramps have magnitude $0.1$ and each zero-load hold lasts ten time units. These larger peaks than in the preceding matched-history experiment are selected to test finite activation resistance. No state is reset. Table~\ref{tab:phasefixed} and Figure~\ref{fig:phasefixed} summarize the calculations.
\begin{table}[htbp]\centering\small\caption{Fixed-energy phase sweep. $\varepsilon_{\rm act}$ is the first sampled deformation with positive phase velocity exceeding $10^{-6}$ on primary loading; a dash indicates no such activation. $\theta_R$ is the phase before reloading, $K_R=K(\theta_R)$, $\theta_f$ the final phase and $D$ cumulative dissipation.}\label{tab:phasefixed}
\begin{tabular}{rrrrrr}\hline
$r_\theta$&$\varepsilon_{\rm act}$&$\theta_R$&$K_R$&$\theta_f$&$D$\\\hline
0&0.974&1.09456&2.49032&3.14159&2.60339\\
0.025&1.374&3.10300&1.77379&3.12072&0.92663\\
0.075&1.942&2.92115&1.78479&3.07894&1.17774\\
0.125&--&0.10000&2.77078&3.02106&2.56667\\
0.250&--&0.10000&2.77078&0.10000&0\\
0.375&--&0.10000&2.77078&0.10000&0\\\hline
\end{tabular}\end{table}
The initial frozen stiffness is $2.77078$. Before reloading, the intermediate resistances $0.025$ and $0.075$ reduce it by approximately 36.0 and 35.6 percent, respectively. Their phase forces satisfy the zero-load arrest inequality, with magnitudes $0.00965$ and $0.05466$. At zero resistance the finite recovery interval leaves transient memory, not a proven arrested state: the force magnitude at reloading is $0.22218$. Its final computed phase is numerically close to the unstable opposed equilibrium and must not be interpreted as robust long-time retention. Resistance $0.125$ prevents first-cycle phase activation but permits second-cycle motion, while the two highest resistances suppress motion in both cycles. The result is therefore a nonmonotone resistance dependence for the specified history, not a universal optimum. Sampled minimum primary reaction slopes for $r_\theta=0,0.025,0.075$ are $-18.616$, $-12.653$, and $2.688$, respectively; these transient slopes are distinct from the equilibrium stability criterion of Section~\ref{sec:phaseinstability}.

The piecewise smooth rate equations were integrated with relative tolerance $10^{-10}$, absolute tolerance $10^{-12}$ and maximum time step $0.1$, repeated with $0.05$ for each case. The largest absolute sampled energy residual, $|W_{\rm ext}-D-(E-E_0)|$, is $2.17\times10^{-9}$, and the maximum difference across saved state, work, reaction and energy columns is $5.69\times10^{-7}$. Here $W_{\rm ext}$ and $D$ are integrated as auxiliary rate equations. These checks concern temporal integration of a restricted mode, not spatial convergence.

\subsection{Complementary amplitude and rate comparisons}
The stress-controlled quartic model retains residual deformations 0.18463 and 0.23856 after the second and third cycles, with maximum equal-stress unloading--reloading gaps 0.03692 and 0.14287. These are separate from the relative-phase model. At fixed stored energy and mesoscopic resistance 0.62, increasing microscopic resistance from 0.58 to 0.70 decreases third-cycle residual deformation from 0.29205 to 0.19415; the gap changes from 0.14291 to 0.14220. At fixed microscopic resistance 0.66, increasing mesoscopic resistance from 0.60 to 0.64 increases the residual from 0.22851 to 0.24860 while reducing the gap from 0.16459 to 0.12114. Supplementary Section 1 provides the resistance sensitivity and energy checks; the full histories are supplied in the computational archive. The parent primary curve was used to fit the compatible compliance, not as independent validation.

The separate viscous phase study with zero dry resistance compares loading rates 0.02, 0.10 and 0.50 and effective inertias 0, 0.1 and 0.5. No appreciable phase transition occurs for the selected small initial perturbation despite crossing equilibrium thresholds. Near alignment, $\eta_\theta\dot\theta\simeq[(p+2d_2)\varepsilon^2-h]\theta$; growth depends on the time integral of the coefficient, not merely its instantaneous sign. The nine reduced histories have maximum absolute energy imbalance $7.92\times10^{-12}$. This is not a continuum dynamic-instability demonstration. Supplementary Section 2 supplies the detailed rate and thermal analyses.

\subsection{Successive deformation cycles and comparison with classical inelasticity}\label{sec:classicalcomparison}
\begin{figure}[htbp]\centering\includegraphics[width=\textwidth]{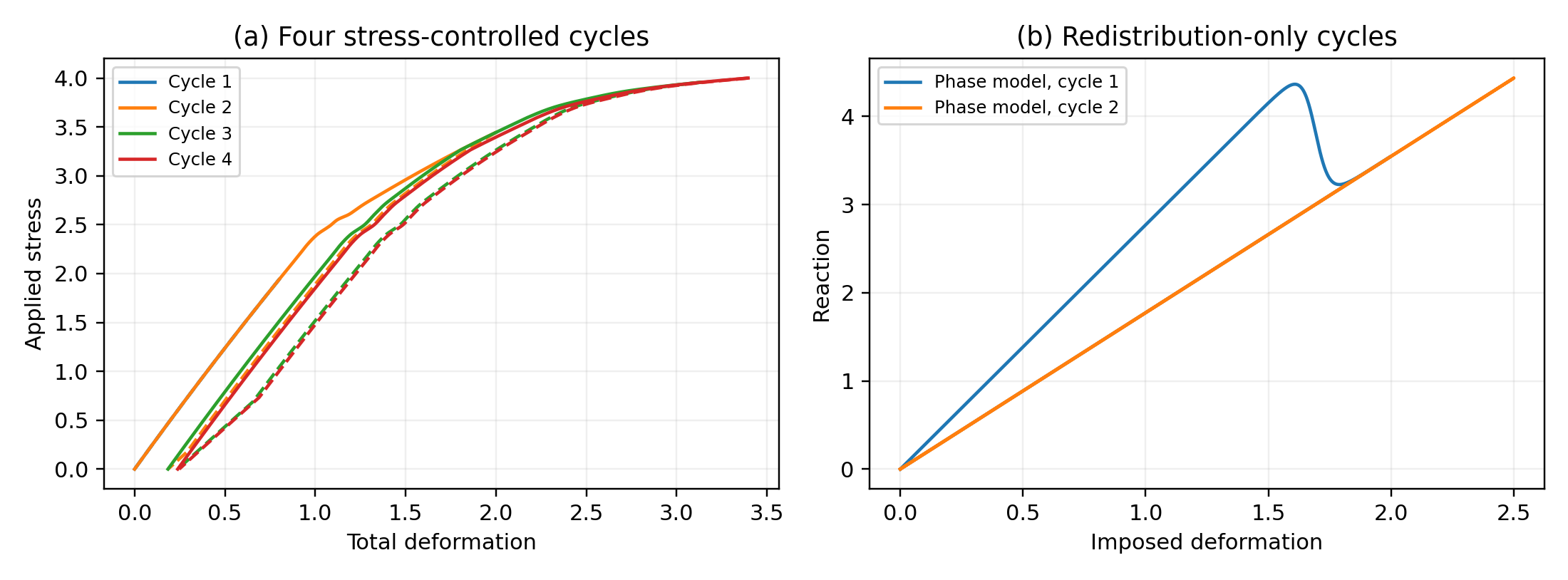}\caption{Successive loading and unloading. (a) Stress-controlled amplitude histories, including zero-stress recovery, from the tabulated compatible response and four-cycle internal evolution. (b) Deformation-controlled phase-only histories with $r_\theta=0.025$; individual content measures are fixed. All quantities are dimensionless.}\label{fig:cycliccurves}\end{figure}

Figure~\ref{fig:cycliccurves} presents the stress--deformation paths of the four-cycle amplitude model and displays the separate phase-only model under two imposed-deformation cycles. In the former, the loading maxima increase from cycle to cycle; solid and dashed curves indicate loading and unloading, and dotted curves indicate zero-stress recovery. The residual total deformations after the four recovery intervals are approximately $0$, $0.18463$, $0.23856$ and $0.24623$. The ideal forward sliding thresholds $P_d=2.3684$ and $P_s=3.635$ distinguish the involvement of the two levels; the finite-rate imperfect paths need not activate exactly at these values. The phase-only model instead passes through zero reaction at zero imposed deformation, retaining a different stiffness because the relative organization has changed. These examples illustrate different constitutive mechanisms; the two panels do not represent a single calibrated material or loading ensemble.

Classical plasticity and continuum damage mechanics \cite{simo1998,lemaitre1990,lemaitre1996} provide essential comparisons. In a scalar small-strain elastoplastic idealization, $\psi_p=K_0(\varepsilon-\varepsilon_p)^2/2$, where $K_0>0$ is the elastic modulus and $\varepsilon_p$ the plastic deformation. The reaction $P_p=K_0(\varepsilon-\varepsilon_p)$ and the yield condition $|P_p|\le Y$ define perfect plasticity with $P_p\dot\varepsilon_p=Y|\dot\varepsilon_p|$ on active flow. Zero stress can coexist with residual deformation, while the elastic unloading modulus is unchanged. In a scalar damage idealization, $\psi_D=(1-D)K_0\varepsilon^2/2$, $0\le D<1$, with damage variable $D$ and driving force $Y_D=K_0\varepsilon^2/2$. Irreversible damage $\dot D\ge0$ gives $Y_D\dot D\ge0$. It changes stiffness without requiring residual deformation. The amplitude model has a plasticity-like additive deformation $A_dx^2+A_sy^2$ and the phase model a damage-like modulus $K(\theta)$. Neither analogy identifies the underlying state variables: the former are geometric mode amplitudes and the latter is a relative spatial translation that can evolve in either direction, including recovery where energetically and kinetically admissible.

\begin{figure}[htbp]\centering\includegraphics[width=\textwidth]{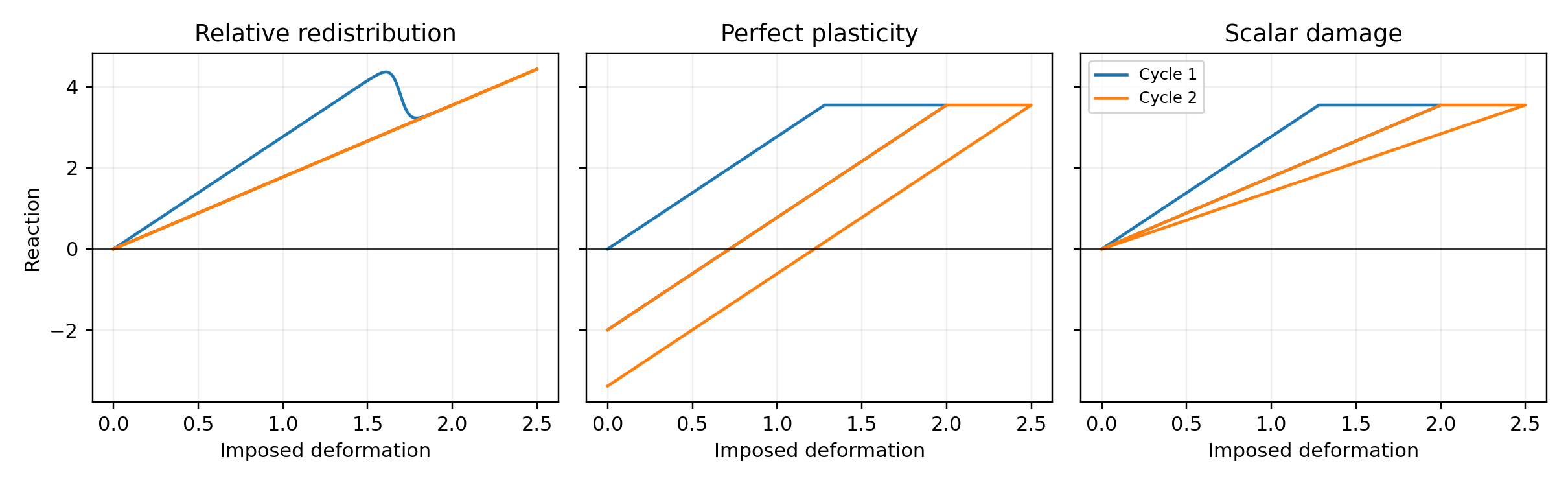}\caption{Matched two-cycle imposed-deformation histories: phase redistribution, elementary perfect plasticity and irreversible scalar damage. The initial stiffness and reaction at the first imposed deformation maximum are matched, not the entire loading path. Negative reaction at zero imposed deformation in the plastic model is not zero-load recovery.}\label{fig:classicalcomparison}\end{figure}

For an illustrative matched comparison, use the two-cycle imposed deformation and phase parameters of Section~\ref{sec:fixedresistance}, with $r_\theta=0.025$. The classical models start from $\varepsilon_p=D=0$. Choose $K_0=K(0.1)=2.77078385$ and $Y=3.54764665$, the phase-model reaction at the first imposed deformation maximum $\varepsilon=2$. Use perfect plasticity with the signed yield condition above, and the scalar damage law
\begin{equation}
 D(t)=\max\left(0,1-\frac{Y}{K_0\max_{0\le s\le t}|\varepsilon(s)|}\right),
\end{equation}
with $D=0$ when the denominator vanishes. The damage law is nondecreasing and produces a stress plateau on first tensile loading beyond $Y/K_0$. These choices match the initial stiffness and first endpoint reaction, not the full primary curve; the comparators are intentionally elementary, without fitted hardening or healing. The imposed deformation and observation times are identical. Plasticity is integrated by the exact scalar stress projection for each monotone deformation increment, and damage is evaluated from the running maximum. Figure~\ref{fig:classicalcomparison} compares the complete paths.
\begin{table}[htbp]\centering\small
\caption{Illustrative comparison. $K_R$ is the initial tangent upon secondary loading from imposed zero deformation; $P_2$ is reaction at the second deformation maximum $2.5$. The plastic state at zero deformation has a negative reaction; its zero-stress deformation is $0.71962$ after the first loading branch.}
\begin{tabular}{lrrrr}\hline
Model&First endpoint&$P(\varepsilon=0)$ after cycle I&$K_R$&$P_2$\\\hline
Phase redistribution&3.54765&0&1.77379&4.43385\\
Perfect plasticity&3.54765&$-1.99392$&2.77078&3.54765\\
Scalar damage&3.54765&0&1.77382&3.54765\\\hline
\end{tabular}\end{table}
The phase-only model and damage model have nearly identical initial reloading slopes in this example, but their second endpoint reactions differ. The phase model can regain stiffness if the phase returns toward alignment, while the specified irreversible scalar damage law cannot. Classical linear viscoelasticity can also exhibit rate-dependent hysteresis and recovery; a Maxwell-type internal strain or standard linear solid with a finite relaxation time does not by itself identify changes in relative defect organization. Generalized plasticity, anisotropic or healing damage, viscoelasticity with nonlinear internal variables, and spatially resolved defect-based theories may reproduce analogous macroscopic curves. The distinctive contribution is the explicit link between these familiar mechanical effects and the evolution and relative spatial organization of multilevel internal geometry. The present comparison illustrates a geometrically motivated alternative and extension of existing constitutive models; it establishes a different state description and particular predictions under specified laws, not a universal experimental discriminator or a claim of superiority over classical or advanced inelastic theories. Distinguishing mechanisms experimentally requires independent observation of internal spatial organization and structural content in addition to cyclic mechanical data.

\subsection{Matched periodic spatial shear cycles and grid refinement}\label{sec:spatial13107}
Consider a scalar anti-plane shear specialization of Section~\ref{sec:relativephase}. On the periodic cell $[0,2\pi)^2$, with a unit reference extent in $Z$, let $e_d^1=\dd X$, $e_d^2=\dd Y$, $e_d^3=m\dd Z$, $\omega_d=0$, $T_s=0$, and $\Omega_s{}^1{}_3=n_\theta\dd X\wedge\dd Y$ with its skew partner, where
\begin{equation}
 m=1+a\cos X\cos Y,\qquad n_\theta=1+b\cos(X+\theta)\cos(Y+\alpha).
\end{equation}
Here $a=b=0.45$ are fixed amplitudes, $\alpha=0.35$ is a fixed transverse phase offset, and $\theta$ is the relative microscopic translation in the $X$ direction. The coframe is nondegenerate, $T_d^3=\dd m\wedge\dd Z$, $S^1=-mn_\theta\dd X\wedge\dd Y\wedge\dd Z$, and $R=0$. All mesoscopic fields are fixed; the periodic rigid translation preserves the microscopic mean and squared norm (respectively $1$ and $1+b^2/4$ for the coefficient $n_\theta$). Norms use the fixed Euclidean reference metric.

Let $u=\varepsilon(X+\chi)$ be a scalar displacement in the $Z$ direction, with prescribed mean shear $\varepsilon$ and periodic zero-mean scalar corrector $\chi$. Write $\langle\cdot\rangle$ for the cell average and $\mathbf e_X$ for the unit reference direction. Adopt the energy per reference volume
\begin{equation}
 E(\varepsilon,\theta)=\min_\chi\tfrac12\varepsilon^2\langle C|\mathbf e_X+\nabla\chi|^2\rangle+h(1-\cos\theta),\quad C=1+4m^2n_\theta^2.
\end{equation}
The shear modulus $C$ and alignment coefficient $h=0.03$ are illustrative constitutive choices. The corrector is determined by $\nabla\cdot[C(\mathbf e_X+\nabla\chi)]=0$; since $C\geq1$, the weak problem is coercive on periodic zero-mean functions. Define the effective modulus $K=\langle C|\mathbf e_X+\nabla\chi|^2\rangle=\langle C(1+\partial_X\chi)\rangle$. The equality follows by testing equilibrium with $\chi$. The nominal reaction is $P=\varepsilon K$, and the reduced configurational force is $F_\theta=-\varepsilon^2K'/2-h\sin\theta$. The derivative of the minimized energy is taken at equilibrium, so no corrector derivative is required in the variational expression. We use $\eta\dot\theta=\operatorname{sgn}(F_\theta)(|F_\theta|-r)_+$ with viscosity $\eta=0.10$ and resistance $r=0.005$; the frozen comparison has $\dot\theta=0$. Both start at $\theta=0.5$. The exact reduced identity is $\dot E=P\dot\varepsilon-\eta\dot\theta^2-r|\dot\theta|$.

The common dimensionless time knots are $0,20,40,50,75,100,110$ with respective mean shears $0,2,0,0,2.5,0,0$, linearly interpolated. A Fourier collocation gradient iteration solves the periodic equilibrium on $N\times N$ grids with $N=16,32,64$. The reference modulus in the iteration is the midpoint of the sampled minimum and maximum of $C$; the iteration is stopped when the maximum gradient update is below $10^{-11}$. Nyquist derivative modes are set to zero. The energy and mean-flux expressions for $K$ agree within $10^{-8}$ at each computed phase. Periodic cubic interpolation of 129 phase samples supplies $K$ and its derivative to the adaptive time integration (relative tolerance $10^{-10}$, absolute tolerance $10^{-12}$, maximum step $0.1$). The local shear magnitude is $|\varepsilon(\mathbf e_X+\nabla\chi)|$; its RMS and sampled maximum are interpolated from the same phase grid. The energy audit is for this interpolated reduced system, not an independent full-field temporal discretization.

\begin{table}[htbp]\centering\small
\caption{Matched spatial cycle: nominal reaction and maximum sampled local shear at the secondary loading maximum $\varepsilon=2.5$.}
\begin{tabular}{r|rr|rr}
\hline
 &\multicolumn{2}{c|}{Frozen}&\multicolumn{2}{c}{Redistribution}\\
$N$ & Reaction & Local maximum & Reaction & Local maximum\\\hline
16&12.356200&4.139504&11.522933&2.958825\\
32&12.356200&4.190538&11.522933&2.960107\\
64&12.356200&4.191488&11.522933&2.960245\\\hline
\end{tabular}\end{table}
At the secondary peak in this original interpolation study the reaction decreases by $6.74$ percent and the sampled local shear maximum by $29.37$ percent on the finest grid. The direct-cell check below gives the refined value $29.38$ percent. The RMS shear changes from $2.736704$ to $2.515526$. The maximum changes by less than $0.023$ percent between $N=32$ and $64$ in either case; these are empirical grid-refinement results, not a proof of convergence of the continuum supremum. For the original 129-sample calculation, at the primary peak the evolving phase is $3.125313$; before secondary loading it is $3.125504$, and at the secondary peak it is $3.131717$. The final phase $3.131769$ satisfies the unloaded arrest inequality $h|\sin\theta|\leq r$. The total evolving dissipation is $0.1790503$ and external work is $0.2353763$; the maximum energy residual over the finest-grid history is below $9\times10^{-10}$. No internal amplitudes are reset or changed.

\paragraph{Independent phase and temporal refinement.} On the fixed $64\times64$ grid, nested periodic phase samples (including the duplicated endpoint) number 129, 257 and 513; reflection in $X$ allows sampling half the interval. The adaptive maximum time step $\Delta t_{\max}$ is first fixed at 0.1, then reduced to 0.05 and 0.025 with 513 samples; solver tolerances and the loading history are unchanged. Table~\ref{tab:phaseconvergence} reports the reaction $P_2$ and sampled maximum shear $g_2$ at the second loading maximum, retained phase $\theta_{\rm ret}$ before reloading, and maximum absolute work--energy residual $\mathcal E_{\rm err}$ over the evolving history. The phase is expressed in radians.
\begin{table}[htbp]\centering\small
\caption{Independent refinement at fixed spatial resolution.}\label{tab:phaseconvergence}
\begin{tabular}{rr|rrrr}\hline
$N_\theta$ & $\Delta t_{\max}$ & $P_2$ & $g_2$ & $\theta_{\rm ret}$ & $\mathcal E_{\rm err}$\\\hline
129 & 0.100 & 11.522933 & 2.96024534 & 3.12550375 & $8.78\,10^{-10}$\\
257 & 0.100 & 11.522933 & 2.96024474 & 3.12550292 & $6.14\,10^{-10}$\\
513 & 0.100 & 11.522933 & 2.96024471 & 3.12550303 & $1.47\,10^{-10}$\\
513 & 0.050 & 11.522933 & 2.96024471 & 3.12550291 & $1.57\,10^{-10}$\\
513 & 0.025 & 11.522933 & 2.96024471 & 3.12550291 & $1.88\,10^{-11}$\\\hline
\end{tabular}\end{table}
On a common 4097-point comparison grid, the maximum differences of the 129- and 257-sample splines from the 513-sample spline are respectively $2.76\times10^{-9}$ and $1.73\times10^{-10}$ for $K$, and $1.75\times10^{-7}$ and $2.11\times10^{-8}$ for $K'$. An additional check at 17 off-grid phases uses direct mechanical solutions and the discrete equilibrium derivative $K'=\langle (\partial_\theta C)|\mathbf e_X+\nabla\chi|^2\rangle$. The maximum differences from the finest spline are $6.13\times10^{-12}$ for $K$ and $2.45\times10^{-9}$ for $K'$; the sampled maximum shear per unit imposed shear differs by at most $3.17\times10^{-5}$ at these test phases. The latter quantity is not necessarily smooth where the maximizing grid point changes. Direct cell solves at the finest-history secondary peak and the frozen initial phase give reactions 11.522933 and 12.356200, and sampled maxima 2.960245 and 4.191664, respectively. The corresponding reductions are 6.74 and 29.38 percent. Total dissipation for the finest run is 0.179050234. These comparisons support numerical robustness within this restricted model; they are not rigorous error bounds for the continuum or convergence tests of an unrestricted transport equation. The spatial-refinement figure uses the original 129-sample history; the final direct-cell values differ slightly from the interpolated sampled maxima in that history.

\begin{figure}[htbp]\centering\includegraphics[width=.96\textwidth]{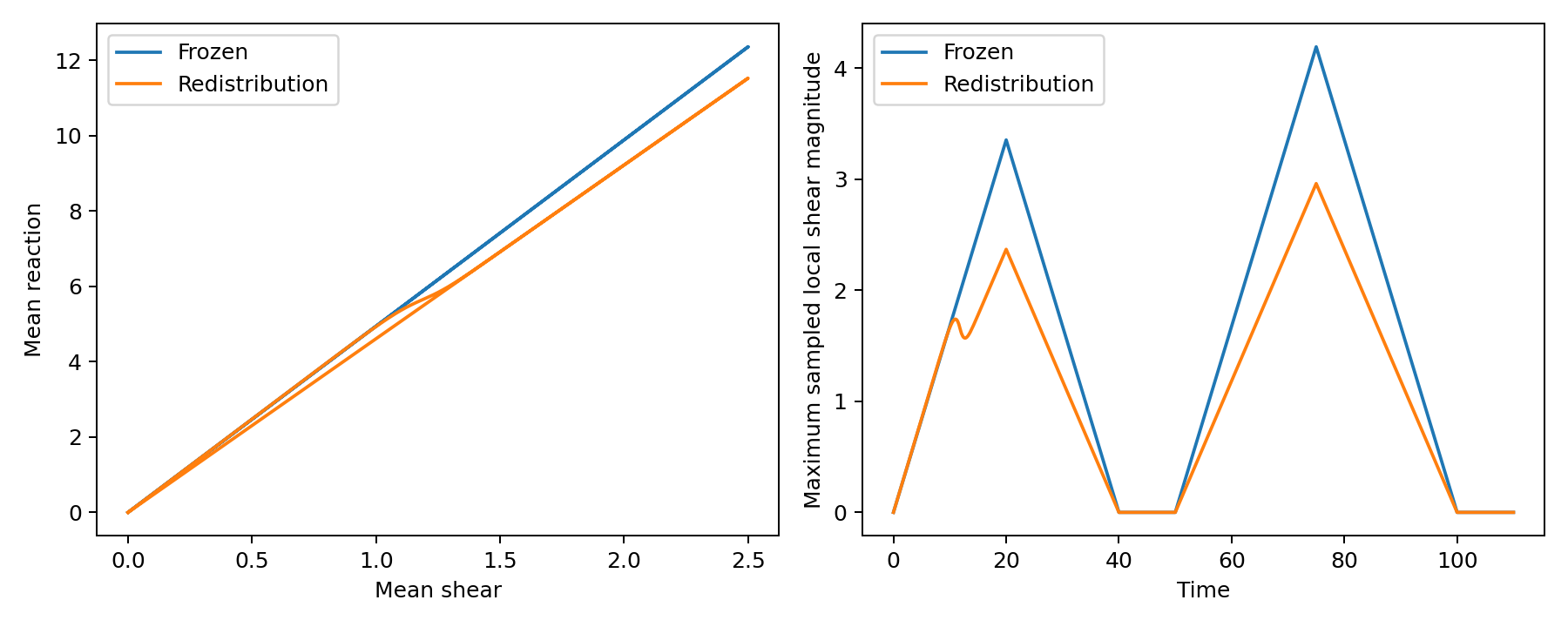}\caption{Matched two-dimensional periodic scalar shear cycles on the $64\times64$ grid: reaction and sampled local shear maximum. Redistribution modifies both the nominal response and the spatial mechanical field at fixed individual content.}\label{fig:spatial13107}\end{figure}

This example demonstrates a larger relative change in local shear than in nominal reaction, for this specific shear specialization. It resolves the spatial mechanical corrector in two dimensions but restricts configurational evolution to one global translation; it is not a full-field configurational transport simulation, a convergence study of a different axial model, or an experimental calibration. Unrestricted continuum stability remains to be investigated. The computational material provides the original six spatial histories and the additional ten refinement histories, phase samples, off-grid checks and integration code.

\section{Discussion and conclusions}\label{sec:old26}
External macroscopic loading can drive internal evolution through constitutive coupling even without direct internal loads. The adjoint projection of internal energetic covectors onto material variations distinguishes redistribution from general structural evolution without double counting power. Canonical Noether identities are distinct from this constitutive driving-force construction.

The exact phase diagnostic and controlled comparisons establish that retaining the separate internal content measures need not retain the mechanical response. A positive frozen modulus can coexist with a negative relaxed tangent in the phase-alignment model; the resulting instability is restricted to coupled dead-load variations. Resistance can preserve a changed phase after unloading or prevent its initial development. In the periodic shear example, the sampled local shear maximum changes more than the nominal reaction under redistribution. The grid refinement concerns the scalar mechanical corrector, not unrestricted transport. These findings motivate spatial observations of internal geometry in addition to macroscopic measurements. They do not establish that other spatially resolved internal-variable theories cannot describe similar effects.

The distinct amplitude model exhibits residual deformation and hysteresis. The cyclic curves and matched elementary plasticity and damage comparisons distinguish additive retained deformation from organization-dependent stiffness. The distinctive contribution is not hysteresis or stiffness degradation alone, but their explicit connection with the evolution and relative spatial organization of multilevel internal geometry. Advanced plasticity, damage and spatial internal-variable theories may describe analogous mechanical effects; the proposed formulation is a geometrically motivated alternative and extension, not their universal replacement. The amplitude model's compatible compliance was fitted to the parent theoretical response \cite{p3}; the comparison is not independent validation. The dynamic phase results distinguish energetic instability from finite-time perturbation growth. No experimental calibration, fully coupled thermal simulation, unrestricted continuum stability or topology-changing evolution is claimed. Local entropy production for general nonlocal mobility and the fully expanded simultaneous-frame identity remain open. Exact equivalence with all mesoscopic Noether balances reported in \cite{p2} is not established; the qualifications in Appendix~\ref{sec:mesoaudit} are essential. The accompanying supplementary material contains sensitivity studies, rate and thermal analyses, reproducibility information and additional variational derivations. Numerical histories and scripts are provided in a separate computational archive. Earlier exploratory examples are not part of the submission supplement.

\appendix
\section{Relative configurational motion as an admissibility specialization}\label{sec:old9}
\label{sec:relative}
Relative transport is considered here as a specialization of the common action, not as a replacement for the unrestricted structural dynamics. In particular, transport of an identically zero primary tensor cannot generate a nonzero tensor; the general theory must retain the possibility of structural excitation. The common-generator, mesoscopic-connection variation of the preceding sections and the comparison-connection variation below are distinct virtual directions; their currents must not be identified without a transformation audit.

Let $\mu$ be a fixed reference volume form. For this particular transport specialization only, abbreviate the difference of connections by $C=\omega_d-\omega_c$. The transformation law in Section~\ref{sec:old2} gives $C'=gCg^{-1}$, which permits a covariant transport variation at fixed compatible geometry. This abbreviation is not an independent field or an additional constitutive characteristic. Define $\mathcal L_v^c=\ii_vD_c+D_c\ii_v$ in the relevant representation. In a local compatible parallel frame $\omega_c=0$, $C=\omega_d$, $D_c=\dd$, and $\mathcal L_v^c=\mathcal L_v$. At fixed macrogeometry the relative variations are
\begin{align}
\delta_d e_d&=\mathcal L_{v_d}^c e_d,&\delta_d\omega_d&=\mathcal L_{v_d}^c C,\\
\delta_s T_s&=\mathcal L_{v_s}^c T_s,&\delta_s\Omega_s&=\mathcal L_{v_s}^c\Omega_s.
\end{align}
Unlisted primary fields are fixed in each virtual direction. The two generators are an optional admissibility choice, not two independently postulated physical mechanisms. Locally these variations integrate to relative pullbacks in a compatible parallel frame; a global bundle lift requires further justification. Smooth pullbacks preserve carrier topology and nonzero character of transported fields, but mixed derived characteristics need not be pullbacks under either motion alone.

The exact induced variations are given in Section~\ref{sec:forces}.
Write $E=\int_{\mathcal B}W$ and define the effective energy covectors $\mathcal E_e,\mathcal E_\omega,\mathcal E_T,\mathcal E_\Omega$ by the bulk first variation
\begin{align}
\delta E=\int_{\mathcal B}\big(&\delta e_d^i\wedge\mathcal E_{ei}+\tfrac12\delta\omega_d{}^i{}_j\wedge\mathcal E_\omega{}^j{}_i\notag\\
&+\delta T_s^i\wedge\mathcal E_{Ti}+\tfrac12\delta\Omega_s{}^i{}_j\wedge\mathcal E_\Omega{}^j{}_i\big).
\end{align}
In the present manuscript's signs, $\mathcal E_{ei}=-\Sigma_{di}+D_dH_i-U_j\Omega_s{}^j{}_i$ and $\mathcal E_{Ti}=A_i-D_dU_i$. The rotational covectors are obtained by skew projection as derived in Section~\ref{sec:internalforces}. Compact support or zero boundary power is assumed. For a tensorial $p$-form $q$ and complementary covector $G$,
\begin{equation}
\int (\mathcal L_v^c q)\wedge G=\int\big[(\ii_vD_cq)\wedge G+(-1)^p(\ii_vq)\wedge D_cG\big],
\end{equation}
where the omitted boundary term is $\int_{\partial\mathcal B}(\ii_vq)\wedge G$ with contracted indices. Thus the relative energetic forces, defined by $\delta_{\rm rel}E=-\int(f_d(v_d)+f_s(v_s))$, are
\begin{align}
f_d(v)={}&-(\ii_vD_ce_d^i)\wedge\mathcal E_{ei}+(\ii_ve_d^i)D_c\mathcal E_{ei}\notag\\
&-\tfrac12(\ii_vD_cC^i{}_j)\wedge\mathcal E_\omega{}^j{}_i+\tfrac12(\ii_vC^i{}_j)D_c\mathcal E_\omega{}^j{}_i,\\
f_s(v)={}&-(\ii_vD_cT_s^i)\wedge\mathcal E_{Ti}-(\ii_vT_s^i)\wedge D_c\mathcal E_{Ti}\notag\\
&-\tfrac12(\ii_vD_c\Omega_s{}^i{}_j)\wedge\mathcal E_\Omega{}^j{}_i-\tfrac12(\ii_v\Omega_s{}^i{}_j)\wedge D_c\mathcal E_\Omega{}^j{}_i.
\end{align}
These projected forces vanish at unrestricted conservative internal stationarity. They are not the Noether source of Ref.~\cite{p2} and do not constitute extra independent equilibrium equations there.
\subsection{Projected dynamics and dissipation}
In a fixed parallel comparison frame set $q_d=(e_d,C)$, $q_s=(T_s,\Omega_s)$ and let $L_\alpha(q)v_\alpha$ denote the corresponding relative variation above. In the transport-only specialization impose $\dot q_\alpha=L_\alpha(q)v_\alpha$ and $\delta q_\alpha=L_\alpha(q)\xi_\alpha$. Let $y$ denote compatible macroscopic placement and rotational variables. Use the kinetic functional $K_0=\int\mathcal K$ with the actual rates, allowing configuration-dependent quadratic inertia and cross-level couplings. Define $p_\alpha=K_{0,\dot q_\alpha}$, $H_\alpha=K_{0,q_\alpha}-\partial_t p_\alpha-E_{q_\alpha}$ and the formal adjoint $L_\alpha^*$ using the complementary-degree pairings. For external macro loading $F_y$ and configurational resistance $r_\alpha$, the Lagrange--d'Alembert principle yields
\begin{align}
L_\alpha^*H_\alpha&=r_\alpha,\\
L_\alpha^*(\partial_t p_\alpha-K_{0,q_\alpha})+r_\alpha&=f_\alpha,\qquad f_\alpha=-L_\alpha^*E_{q_\alpha},\\
\partial_t K_{0,\dot y}-K_{0,y}+E_y&=F_y.
\end{align}
Here functional derivatives and adjoints are bulk expressions, with boundary terms suppressed. This follows by integrating the rate variation in time and then projecting onto the admissible virtual directions. Unrestricted internal variations are not imposed simultaneously in this specialization.

Optional distinct carrier inertia, if independently justified, is defined by
\begin{equation}K_v=\frac12\sum_\alpha\int m_\alpha g_0(v_\alpha,v_\alpha)\mu.\end{equation}
The reference mass coefficients and metric are fixed and positive. The pullback convention gives $\delta v=\partial_t\xi+[\xi,v]$. With $p_{vi}=\delta K_v/\delta v^i$ as a coordinate density, its projected inertial term is
\begin{equation}
I_{vi}=\partial_t p_{vi}-\partial_j(p_{vi}v^j)-p_{vj}\partial_i v^j.
\end{equation}
Add this term to the left side of the projected balance only if it does not duplicate field inertia. For autonomous energy, fixed comparison data and no unaccounted boundary power, testing by the actual rates gives
\begin{equation}
\frac{d}{dt}(K_0+K_v+E)=P_{\rm ext}-\sum_\alpha\int r_\alpha(v_\alpha).
\end{equation}
A convex dissipation potential $\mathcal D_\alpha(v)$ per reference volume, nonnegative and zero at zero, gives $r_\alpha\in\partial\mathcal D_\alpha$ in density conventions and nonnegative resistance power. Neglecting inertia gives $f_\alpha\in\partial\mathcal D_\alpha(v_\alpha)$ in the same conventions. A positively homogeneous threshold permits sticking and reverse motion; hysteresis is not implied by transport alone. A moving comparison connection would add power terms not derived here.

Setting $v_\alpha=0$ freezes the internal fields in this specialization. It does not recover the unrestricted model of Ref.~\cite{p3}. To recover that model one must restore unrestricted internal rates and variations and the original kinetic energy and remove the additional resistance and carrier inertia. A simultaneous mobility specialization is given in Section~\ref{sec:old14}; it avoids adding the projected power a second time. These projected equations are not asserted to be the EJMS-A Noether balances.
\section{Variational audit and stationary configurational coupling}\label{sec:old12}
\label{sec:audit4}
In this audit we distinguish the stored-energy covectors, the full Lagrangian residuals, the projected relative driving forces, and the sources in a decomposed Noether current. The calculations below do not impose separate physical evolution mechanisms. The stationary excitation-current calculation assumes unrestricted internal equilibrium; it is not a transport-only or dissipative balance.

The internal covectors are those of Section~\ref{sec:internalforces}. In this audit write $D=D_d$, $e=e_d$, $T=T_d$, and $\Omega=\Omega_d$. The configurational boundary functional is derived in Section~\ref{sec:old4}.

\subsection{Comparison with the mesoscopic Noether balances}\label{sec:mesoaudit}
For this subsection only let $\Sigma,M,H,O,P,Q$ denote the Lagrangian conjugates as in Ref.~\cite{p2}, Eq.~(36), with its rotational pairing (no factor $1/2$). In particular $H,O$ in this subsection are not the positive stored-energy derivatives used elsewhere in this manuscript. Direct integration by parts gives the bulk residuals
\begin{align}
 E_i&=\Sigma_i+DH_i-\partial_t P_i,\\
 E^j{}_i&=\operatorname{skew}(M^j{}_i+DO^j{}_i+e^j\wedge H_i-\partial_t Q^j{}_i).
\end{align}
To make the correspondence explicit, write superscripts $L$ for the no-half Lagrangian convention above and $W$ for the stored-energy convention of Section~\ref{sec:internalforces}. In the fixed-frame mesoscopic restriction with rate-only kinetic energy,
\begin{align}
 \Sigma^L&=\Sigma_d,& M^L&=M_d/2,& H^L&=-H^W,\\
 O^L&=-O^W/2,& P^L&=P^d,& Q^L&=Q_d/2.
\end{align}
Here the equalities are understood under the same index ordering and skew pairing; $H^W,O^W$ are the excitations denoted by $H,O$ in the main text. Equivalently define $\bar O=-O^L$, $\bar H=-H^L$, keeping the no-half convention for all rotational quantities. The equations obtained by stationarity then read
\begin{align}
 D\bar H_i+\partial_t P_i^L&=\Sigma_i^L,\\
 \operatorname{skew}(D\bar O^j{}_i+\partial_t Q^{L,j}{}_i+e^j\wedge\bar H_i)&=M^{L,j}{}_i.
\end{align}
These recover the structure of Eqs.~(38)--(39) of Ref.~\cite{p2} with the indicated reinterpretation and skew projection. They do not recover those equations literally if the excitations retain their Lagrangian-derivative definitions in Eq.~(34). The same mapping applies to natural boundary work: for the action $K-W$ the conservative internal spatial boundary form is minus the stored-energy boundary form. The rate-only assumption is necessary to omit configuration derivatives of kinetic energy; it is exactly the assumption of Eq.~(88) of the pre-proof.

The spatial and temporal first-variation forms are respectively $\Theta=\delta e^i\wedge H_i+\delta\omega^i{}_j\wedge O^j{}_i$ and $\Psi=\delta e^i\wedge P_i+\delta\omega^i{}_j\wedge Q^j{}_i$. For constant Cartesian $E_A$ let $\delta_A$ be ordinary Lie differentiation of both fields. For a homogeneous Lagrangian three-form $\LL$ the direct identity is
\begin{align}
 S_A^{\rm can}&=\Theta(\delta_A)-\ii_{E_A}\LL, & P_A^{\rm can}&=\Psi(\delta_A),\\
 dS_A^{\rm can}+\partial_t P_A^{\rm can}&=-\delta_A e^i\wedge E_i-\delta_A\omega^i{}_j\wedge E^j{}_i.
\end{align}
Explicit material inhomogeneity adds the negative explicit derivative of $\LL$. Define $i_A=\ii_{E_A}$ and
\begin{align}
 B_A&=(i_A e^i)H_i+(i_A\omega^i{}_j)O^j{}_i,\\
 Z_A&=(i_A e^i)P_i+(i_A\omega^i{}_j)Q^j{}_i,\\
 S_A^0&=(i_A e^i)\Sigma_i+(i_A\omega^i{}_j)M^j{}_i-i_A\LL,\\
 C_A&=(i_A T^i)\wedge H_i+(i_A\Omega^i{}_j)\wedge O^j{}_i.
\end{align}
The ordinary Cartan formulas $\delta_A e=i_A T+D(i_A e)-(i_A\omega)e$, $\delta_A\omega=i_A\Omega+D(i_A\omega)$, and the on-shell residual equations give
\begin{align}
 S_A^{\rm can}={}&S_A^0+C_A+dB_A-\partial_t Z_A\notag\\
 &+(i_A J^i)P_i+(i_A K^i{}_j)Q^j{}_i.
\end{align}
Thus $\widetilde S_A=S_A^{\rm can}+\partial_t Z_A-dB_A$ and $\widetilde P_A=P_A^{\rm can}-dZ_A$ satisfy the same balance. In the stationary homogeneous limit, $dS_A^0=-dC_A$. This explicitly retains rate terms and makes the current-representation freedom visible.

\paragraph{Material rotations in the same mesoscopic restriction.}
Let $J_{AB}=X_AE_B-X_BE_A$ in a fixed Cartesian chart. For a one-form $q$, put $I_{AB}q=q_B\vartheta_A-q_A\vartheta_B$. Then $\mathcal L_{J_{AB}}q=X_A\partial_Bq-X_B\partial_Aq+I_{AB}q$. Substitution into the first-variation boundary forms yields the total canonical currents
\begin{align}
 S_{AB}^{\rm can}&=X_AS_B^{\rm can}-X_BS_A^{\rm can}+\Theta(I_{AB}e,I_{AB}\omega),\\
 P_{AB}^{\rm can}&=X_AP_B^{\rm can}-X_BP_A^{\rm can}+\Psi(I_{AB}e,I_{AB}\omega).
\end{align}
In these expressions $\Theta$ and $\Psi$ are the spatial and temporal boundary pairings defined above. If the complete reference data and action admit material rotation symmetry, the on-shell homogeneous conservative balance is $dS_{AB}^{\rm can}+\partial_t P_{AB}^{\rm can}=0$. With translation symmetry as well, the divergence of the intrinsic contribution is $-\vartheta_A\wedge S_B^{\rm can}+\vartheta_B\wedge S_A^{\rm can}$. Thus the orbital coupling is already included in the divergence of the orbital current. These identities are obtained from ordinary material pullbacks in the fixed frame, not from independent gauge rotations. They are not an identification with the particular split rotational current of Appendix B of Ref.~\cite{p2}. In particular the temporal canonical current has spatial degree three.

\paragraph{Comparison with the accepted pre-proof.} Ref.~\cite{p2}, Eqs.~(33)--(36), defines excitations as Lagrangian conjugates, whereas Eqs.~(37)--(39) have the derivative signs appropriate to negative Lagrangian excitations. A consistent change of convention must change the first variation as well. Appendix A, Eqs.~(160)--(163), decomposes $S_A^{\rm ext}=S_A+\Phi_A$ and gives $DS_A+\partial_t\Pi_A=-D\Phi_A$, but Eqs.~(168)--(170) identify $D\Phi_A$ with the positive displayed source. These statements cannot all hold with the same signs unless the source is zero. Also the expression in Eq.~(157) has degree two under Eq.~(36), whereas a spatial configurational momentum must have degree three. The two-form $Z_A$ above enters the improved momentum through $dZ_A$, not as a momentum by itself. The localized total derivative in Eq.~(158) alone cannot imply a local balance for compactly supported test functions; the local first-variation identity and symmetry supply the needed argument. These are audit findings concerning the journal pre-proof, not a claim that a publisher correction has been issued. Appendix B, Eqs.~(179)--(183), similarly requires, algebraically, $R_{AB}=-D\Psi_{AB}-\vartheta_A\wedge\Phi_B+\vartheta_B\wedge\Phi_A$ if the stated homogeneous extended identity and both decompositions hold with unchanged temporal currents. Exact agreement with the reported EJMS-A source and moment remains unproved. A sign change by itself does not establish it. Moreover, with literal Lagrangian excitations, the excitation part of the canonical current $C_A$ above has the opposite sign to the ordering $H_i\wedge i_AT^i+O^j{}_i\wedge i_A\Omega^i{}_j$ in Eq.~(156). The change of convention and the current decomposition must therefore be made together.

\subsection{Stationary multilevel excitation-current identity}
We return to the stored-energy convention and rotational factor $1/2$ of the present manuscript. Define
\begin{align}
 \Phi_A^d&=H_i\wedge i_A T^i+\tfrac12 O^j{}_i\wedge i_A\Omega^i{}_j,\\
 \Phi_A^s&=U_i i_A S^i+\tfrac12 V^j{}_i i_A R^i{}_j,\qquad \Phi_A=\Phi_A^d+\Phi_A^s.
\end{align}
These are two-forms. Their relative signs in any total Noether representative must be derived, not assumed: for example the negative stored-energy localization coefficient in Section 4.1 of the supplementary document has mesoscopic excitation part $+\Phi_A^d$ but microscopic excitation part $-\Phi_A^s$. The sum above is a selected excitation-current identity, not yet an identification with that localization coefficient.

Set all four effective stored-energy covectors to zero. The stationary equations give
\begin{align}
 DH_i&=\Sigma_{di}+U_j\Omega_s{}^j{}_i,& DU_i&=A_i,\\
 DO^j{}_i&=M_d{}^j{}_i-e^j\wedge H_i+e^i\wedge H_j\notag\\
 &\quad-T_s^jU_i+T_s^iU_j-[\Omega_s,V]^j{}_i,\\
 DV^j{}_i&=B^j{}_i-e^jU_i+e^iU_j.
\end{align}
The graded product rule, skew contraction, and Cartan identities then give
\begin{equation}
 d\Phi_A=R_A^d+R_A^s+\mathcal G_A^d+\mathcal G_A^s+\mathcal R_A^{ds},
\end{equation}
where
\begin{align}
 R_A^d&=(i_AT^i)\wedge\Sigma_{di}+\tfrac12(i_A\Omega^i{}_j)\wedge M_d{}^j{}_i,\\
 R_A^s&=(i_AS^i)\wedge A_i+\tfrac12(i_AR^i{}_j)\wedge B^j{}_i,\\
 \mathcal G_A^d&=-H_i\wedge\mathcal L_{E_A}^{\omega_d}T^i
 -\tfrac12 O^j{}_i\wedge\mathcal L_{E_A}^{\omega_d}\Omega^i{}_j\notag\\
 &\quad+H_i\wedge\Omega^i{}_j(i_Ae^j),\\
 \mathcal G_A^s&=U_i\mathcal L_{E_A}^{\omega_d}S^i+\tfrac12 V^j{}_i\mathcal L_{E_A}^{\omega_d}R^i{}_j,\\
 \mathcal R_A^{ds}&=U_j\Omega_s{}^j{}_i\wedge i_AT^i-U_i T_s^j\wedge i_A\Omega^i{}_j\notag\\
 &\quad-\tfrac12[\Omega_s,V]^j{}_i\wedge i_A\Omega^i{}_j-U_i e^j\wedge i_AR^i{}_j.
\end{align}
To verify the cancellation within $\mathcal G_A^d$, use $D(i_AT^i)=\mathcal L_{E_A}^{\omega_d}T^i-(i_A\Omega^i{}_j)\wedge e^j-\Omega^i{}_j(i_A e^j)$ and $D(i_A\Omega)=\mathcal L_{E_A}^{\omega_d}\Omega$. The term $H_i\wedge(i_A\Omega^i{}_j)\wedge e^j$ cancels $-e^j\wedge H_i\wedge i_A\Omega^i{}_j$ by two interchanges of one-forms. For the microscopic terms, $DS=DR=0$ on the spatial three-manifold by degree, hence $D(i_AS)=\mathcal L_{E_A}^{\omega_d}S$ and similarly for $R$. The last term of $\mathcal R_A^{ds}$ equals $-U_i(i_Ae^j)R^i{}_j$, since $e^j\wedge R^i{}_j=0$. Each term in the balance is a three-form. No general cancellation of the full cross-level expression has been established.

\paragraph{Local test of the derivative remainder.}
The Bianchi identities alone cannot cancel the derivative remainder. For example, on a Cartesian patch take $e^1=f(Y)dX$, $e^2=dY$, $e^3=dZ$, $f>0$, and $\omega=0$. Let $H_1=*T^1=-f' dZ$ with the reference Euclidean Hodge star and $H_2=H_3=0$, and use $E_A=\partial_Y$. Then $T^1=f'dY\wedge dX$, $DT=0$, $\Omega=0$, and $-H_1\wedge\mathcal L_{E_A}T^1=-f'f''dX\wedge dY\wedge dZ$. It is nonzero wherever $f'f''\ne0$. If the translational stationary equation is used to set $\Sigma_{d1}=DH_1$, one obtains $R_A^d=-f'f''dX\wedge dY\wedge dZ$ and $d\Phi_A^d=-2f'f''dX\wedge dY\wedge dZ$. This is a local kinematic and translational check, not a claimed solution of the complete rotational boundary-value problem. It illustrates explicitly the derivative term that is not eliminated by Bianchi identities.

\subsection{Reduction and scope}
Suppressing the microscopic sector (including its constitutive contributions) gives $d\Phi_A^d=R_A^d+\mathcal G_A^d$. The simplified Peach--Koehler-type expression $d\Phi_A^d=R_A^d$ requires $\mathcal G_A^d=0$, for example vanishing curvature together with covariantly translation-invariant torsion in the selected direction. Bianchi identities alone do not imply this condition. In the stationary homogeneous mesoscopic canonical calculation with the present stored-energy convention and $\LL=-W$, the current is $S_A^0+\Phi_A^d$ up to an exact spatial term; the corresponding source is therefore $-d\Phi_A^d$, not $+d\Phi_A^d$. The overall force sign, the current representation, and normalization must be matched together. The microscopic suppression establishes a reduction of the new excitation-current identity, not exact equality to every equation of Ref.~\cite{p2}. Recovering the original mechanical model also requires the identification of the remaining compatible and mesoscopic variables, constitutive laws, rates and admissible variations. These qualifications are essential to the comparison.

\section{Moving frames and dynamic configurational identities}\label{sec:old13}
Let $\widehat\omega_d=\omega_d+\lambda_d\,dt$, with $\lambda_d$ prescribed temporal comparison data, rather than an additional physical inertia. For vector-valued forms $\nabla_t=\partial_t+\lambda_d$ and for endomorphism-valued forms $\nabla_t=\partial_t+[\lambda_d,\cdot]$. The rates are
\begin{align}
 J_d&=\nabla_te_d,&K_d&=\partial_t\omega_d-D_d\lambda_d,\\
 L_s&=\nabla_tT_s,&N_s&=\nabla_t\Omega_s.
\end{align}
Under a simultaneous local frame rotation $g$, $\omega_d'=g\omega_dg^{-1}-(dg)g^{-1}$ and $\lambda_d'=g\lambda_dg^{-1}-(\partial_tg)g^{-1}$. All four rates transform tensorially. The commutator $[\nabla_t,D_d]$ acts by $K_d\wedge$ on vector-valued forms and by the graded commutator on endomorphism-valued forms. Hence
\begin{align}
 \nabla_tT_d&=D_dJ_d+K_d\wedge e_d,&\nabla_t\Omega_d&=D_dK_d,\\
 \nabla_t S&=D_dL_s+K_d\wedge T_s-N_s\wedge e_d-\Omega_s\wedge J_d,\\
 \nabla_tR&=D_dN_s+[K_d,\Omega_s].
\end{align}
The constitutive dependence must respect the common frame transformation of Section~\ref{sec:old2}. Physical Cosserat rotation is not a change of representation.

\subsection{Temporal connection response and local frame identity}
In this appendix only, write $\mathcal E^{\mathcal L}_q$ for the full Lagrangian residual (distinct from the stored-energy covector $\mathcal E_q$ of Section~\ref{sec:internalforces}), using the rotational pairing of Section~\ref{sec:forces}. The internal temporal boundary three-form is
\begin{align}
 \Psi_{\rm int}(\delta q)={}&\delta e_d^i\wedge P_i^d+\tfrac12\delta\omega_d{}^i{}_j\wedge Q_d{}^j{}_i\notag\\
 &+\delta T_s^i\wedge\Pi_i+\tfrac12\delta\Omega_s{}^i{}_j\wedge\Xi^j{}_i.
\end{align}
The rate variations contain the additional terms $\delta\lambda_d e_d$, $-D_d\delta\lambda_d$, $\delta\lambda_dT_s$, and $[\delta\lambda_d,\Omega_s]$, respectively, besides the covariant temporal derivatives of the primary variations. With no other explicit dependence on $\lambda_d$, integration by parts gives
\begin{align}
 \delta_\lambda\mathcal L&=\tfrac12\operatorname{tr}(\delta\lambda_d\mathfrak J)-\tfrac12d\operatorname{tr}(\delta\lambda_dQ_d),\\
 \mathfrak J^j{}_i&=D_dQ_d{}^j{}_i+e_d^j\wedge P_i^d-e_d^i\wedge P_j^d\notag\\
 &\quad+T_s^j\wedge\Pi_i-T_s^i\wedge\Pi_j+[\Omega_s,\Xi]^j{}_i.
\end{align}
For a skew infinitesimal frame parameter $\alpha$, $\delta_\alpha\omega_d=-D_d\alpha$, $\delta_\alpha\lambda_d=-\nabla_t\alpha$, $\delta_\alpha e_d=\alpha e_d$, $\delta_\alpha T_s=\alpha T_s$, and $\delta_\alpha\Omega_s=[\alpha,\Omega_s]$. Integration by parts for compactly supported $\alpha$ gives the internal coefficient
\begin{align}
 \mathfrak I^j{}_i={}&D_d\mathcal E^{\mathcal L}_\omega{}^j{}_i+e_d^j\wedge\mathcal E^{\mathcal L}_{ei}-e_d^i\wedge\mathcal E^{\mathcal L}_{ej}\notag\\
 &+T_s^j\wedge\mathcal E^{\mathcal L}_{Ti}-T_s^i\wedge\mathcal E^{\mathcal L}_{Tj}+[\Omega_s,\mathcal E^{\mathcal L}_\Omega]^j{}_i+\nabla_t\mathfrak J^j{}_i.
\end{align}
Simultaneous frame invariance implies the off-shell identity $\mathfrak I+\mathfrak I_c+\mathfrak I_{\rm ref}\equiv0$, where the last two coefficients arise from the compatible macroscopic variables and any remaining transforming background data. They have not been expanded here. In particular neither $\mathfrak J=0$ nor $\mathfrak I=0$ is imposed as an independent physical equation.

\subsection{Covariant representation of mechanical power}
The temporal comparison connection in this appendix is prescribed as representation data. Locally in time it can be removed by solving $\partial_tg=g\lambda_d$ with an orthogonal initial value. In that temporal gauge the four internal covariant rates are ordinary time derivatives. Transforming back gives the displayed covariant transport identities, including the microscopic identities for $S$ and $R$. The physical macroscopic velocity and angular velocity are transported as physical quantities; the latter must not be replaced by an inhomogeneously transforming temporal comparison connection. The compatible orientation and any background data must be represented consistently in the same change of frame.

For a genuinely frame-covariant constitutive law, the contractions of tensorial rates with their conjugates, and the physical power and energy, are invariant under a change of representation. Hence the integrated energy balance derived in the temporal gauge is also valid in a moving representation of the same physical process, provided the complete compatible variables, applied loads, boundary data and reference quantities are transformed consistently. This argument does not establish invariance of arbitrary constitutive dependence on connection coefficients, nor does it identify a prescribed physical temporal connection with a pure change of frame. The response $\mathfrak J$ derived above would enter the power accounting if temporal comparison data were independently varied or physically driven. No independent equation $\mathfrak J=0$ is assumed.

For the configurational channel, if $\dot q_{\rm conf}=\mathcal T_qv$ in the temporal gauge, the bulk power satisfies $\langle G,\mathcal T_qv\rangle=\langle\mathcal T_q^*G,v\rangle+\int_{\partial\mathcal B}B_G(v)$, where $B_G$ is the boundary expression of Section~\ref{sec:old4} with $F$ replaced by $G$. Under homogeneous adjoint-compatible traces this surface term vanishes; otherwise it must be retained in the power accounting together with the action boundary terms, without counting the same work twice. A nonlocal positive operator can guarantee integrated dissipation without guaranteeing its pointwise sign. A local entropy flux and heat-source closure for general nonlocal mobility is therefore not established here. The full expansion of the simultaneous-frame Noether identity, including the compatible and background coefficients, also remains open.

\section*{Declaration of generative AI and AI-assisted technologies in the manuscript preparation process}
During the preparation of this work, the author used ChatGPT (OpenAI) to assist with manuscript organization, language editing, mathematical consistency checks, and computational implementation. The author subsequently reviewed and edited the resulting content and takes full responsibility for the scientific content of the published article.


\begin{thebibliography}{99}
\small
\bibitem{cosserat} E. Cosserat and F. Cosserat, Th\'eorie des corps d\'eformables, Hermann, Paris, 1909.
\bibitem{eringen} A. C. Eringen, Microcontinuum Field Theories I: Foundations and Solids, Springer, 1999. doi:10.1007/978-1-4612-0555-5.
\bibitem{bilby} B. A. Bilby, R. Bullough and E. Smith, Continuous distributions of dislocations: a new application of the methods of non-Riemannian geometry, Proceedings of the Royal Society A 231 (1955), 263--273. doi:10.1098/rspa.1955.0171.
\bibitem{noether} E. Noether, Invariante Variationsprobleme, Nachrichten von der Gesellschaft der Wissenschaften zu G\"ottingen, Mathematisch-Physikalische Klasse (1918), 235--257.
\bibitem{lazar} M. Lazar, On microcontinuum field theories: the Eshelby stress tensor and incompatibility conditions, Philosophical Magazine (2007), 3853--3870. doi:10.1080/14786430701452138.
\bibitem{acharya} A. Acharya, A model of crystal plasticity based on the theory of continuously distributed dislocations, Journal of the Mechanics and Physics of Solids 49 (2001), 761--784. doi:10.1016/S0022-5096(00)00060-0.
\bibitem{mielke} A. Mielke and T. Roub\'i\v{c}ek, Rate-Independent Systems: Theory and Application, Springer, 2015. doi:10.1007/978-1-4939-2706-7.
\bibitem{steinberg2006} L. Steinberg, Mesoelastic Deformation with Strain Singularities, Mathematics and Mechanics of Solids (2006). doi:10.1177/1081286505044136.
\bibitem{eshelby} J. D. Eshelby, The force on an elastic singularity, Philosophical Transactions of the Royal Society A 244 (1951), 87--112.
\bibitem{gurtin} M. E. Gurtin, Configurational Forces as Basic Concepts of Continuum Physics, Springer, 2000.
\bibitem{maugin} G. A. Maugin, Material Inhomogeneities in Elasticity, Chapman and Hall, 1993.
\bibitem{klarbring} A. Klarbring, Models of Mechanics, Springer, 2006.
\bibitem{p2} L. Steinberg, Mesoelasticity of Cosserat solids with distributed defects, European Journal of Mechanics / A Solids (2026), doi:10.1016/j.euromechsol.2026.106340. Journal pre-proof, accepted August 14, 2026.
\bibitem{p3} L. Steinberg, Deformation of Material Bodies with Mesoscopic and Microscopic Substructures, Manuscript submitted to ZAMM, November 2026.

\bibitem{kadic1983} A. Kadi\'c and D. G. B. Edelen, A Gauge Theory of Dislocations and Disclinations, Lecture Notes in Physics 174, Springer, 1983. doi:10.1007/3-540-11977-9.
\bibitem{edelen1988} D. G. B. Edelen and D. C. Lagoudas, Gauge Theory and Defects in Solids, North-Holland, 1988.
\bibitem{edelen1972} D. G. B. Edelen, A nonlinear Onsager theory of irreversibility, International Journal of Engineering Science 10 (1972), 481--490.
\bibitem{yavari2012} A. Yavari and A. Goriely, Riemann--Cartan geometry of nonlinear dislocation mechanics, Archive for Rational Mechanics and Analysis 205 (2012), 59--118.
\bibitem{nemeth2024} B. N\'emeth and R. Adhikari, A geometric formulation of Schaefer's theory of Cosserat solids, Journal of Mathematical Physics 65 (2024), 061902.
\bibitem{sozio2023} F. Sozio and A. Yavari, A geometric field theory of dislocation mechanics, Journal of Nonlinear Science 33 (2023), 83.
\bibitem{torquato2002} S. Torquato, Random Heterogeneous Materials: Microstructure and Macroscopic Properties, Springer, 2002. doi:10.1007/978-1-4757-6355-3.
\bibitem{jakobsen2019} A. C. Jakobsen, H. Simons, W. Ludwig, C. Yildirim, H. Leemreize, L. Porz, C. Detlefs and H. F. Poulsen, Mapping of individual dislocations with dark-field X-ray microscopy, Journal of Applied Crystallography 52 (2019), 122--132.
\bibitem{borgi2025} S. Borgi, G. Winther and H. F. Poulsen, Individual dislocation identification in dark-field X-ray microscopy, Journal of Applied Crystallography 58 (2025), 813--821. doi:10.1107/S1600576725002614.
\bibitem{simo1998} J. C. Simo and T. J. R. Hughes, Computational Inelasticity, Springer, 1998. doi:10.1007/b98904.
\bibitem{lemaitre1990} J. Lemaitre and J.-L. Chaboche, Mechanics of Solid Materials, Cambridge University Press, 1990.
\bibitem{lemaitre1996} J. Lemaitre, A Course on Damage Mechanics, 2nd ed., Springer, 1996. doi:10.1007/978-3-642-18255-6.
\end{thebibliography}
\end{document}